\documentclass[12pt]{article}
\pdfoutput=1
\usepackage{comment}
\usepackage{amsmath}
\usepackage{amssymb}
\usepackage{nccmath}
\usepackage{graphicx}
\usepackage{animate}
\usepackage{here}
\usepackage{subcaption}
\usepackage{url}
\usepackage[sort&compress, numbers, merge]{natbib}
\usepackage{braket}
\usepackage[italicdiff]{physics}
\usepackage{tikz}
\usepackage[compat=1.1.0]{tikz-feynhand}
\usepackage{slashed}
\usepackage{mathtools}
\usepackage{bbold}
\usepackage{pgfplots}
\usepackage{tcolorbox}
\usepackage{booktabs}
\usepackage{graphicx}
\usepackage{placeins}

\tcbuselibrary{raster,skins}
\tcbuselibrary{theorems}

\usepackage{pgfplots}  
\usetikzlibrary{arrows.meta,arrows,angles,calc,perspective} 

\usepackage{tikz-3dplot}
 \tdplotsetmaincoords{60}{115}
\pgfplotsset{compat=newest}

\usetikzlibrary{3d}
\usetikzlibrary{calc}
\pgfplotsset{compat=newest}

\usetikzlibrary{decorations.markings}

\usepackage{todonotes}
\newcommand{\1}{\mathbb{1}}

\newcommand{\SU}{\mathrm{SU}}

\newcommand{\version}{arXiv2}
\DeclareRobustCommand{\modifiedat}[2]{%
\ifthenelse{\equal{\version}{#1}}{\textcolor{red}{#2}}{#2}%
}

\numberwithin{equation}{section}

\usepackage[colorlinks=true, linkcolor=blue, citecolor=blue,
urlcolor=black]{hyperref} 
\usepackage[capitalize]{cleveref}
\crefformat{section}{Sec.\,#2#1#3}
\Crefformat{section}{Section~#2#1#3}
\crefformat{equation}{Eq.\,(#2#1#3)}
\Crefformat{equation}{Equation~(#2#1#3)}
\crefformat{figure}{Fig.\,#2#1#3}
\Crefformat{figure}{Figure~#2#1#3}

 \DeclareSymbolFontAlphabet{\mathbb}{AMSb}                
\begin{document}
\def\ps{\mathbf{p}}
\def\PS{\mathbf{P}}
\baselineskip 0.6cm
\def\simgt{\mathrel{\lower2.5pt\vbox{\lineskip=0pt\baselineskip=0pt
           \hbox{$>$}\hbox{$\sim$}}}}
\def\simlt{\mathrel{\lower2.5pt\vbox{\lineskip=0pt\baselineskip=0pt
           \hbox{$<$}\hbox{$\sim$}}}}
\def\simprop{\mathrel{\lower3.0pt\vbox{\lineskip=1.0pt\baselineskip=0pt
             \hbox{$\propto$}\hbox{$\sim$}}}}
\def\tr{\mathop{\mathrm{tr}}}

\def\uoneG{\mathrm{U}(1)_{G}}
\def\VG{V}
\def\VH{v}
\def\azimuth{\theta}
\newcommand{\az}{\azimuth}
\def\zenith{\theta_s}
\def\higgsprofile{\xi}
\def\Newton{G_{\mathrm{N}}}

\begin{titlepage}

\begin{flushright}
IPMU26-0043
\end{flushright}

\vskip 1.1cm

{\centering
{\Large \bf 
Beyond the Abrikosov–Nielsen–Olesen String in an SU(2) Gauge Theory}

\vskip 1.2cm
Akifumi Chitose$^{a}$, 
Masahiro Ibe$^{a,b}$ and
Satoshi Shirai$^{b}$
\vskip 0.5cm

{\it

$^a$ {ICRR, The University of Tokyo, Kashiwa, Chiba 277-8582, Japan}

$^b$ {Kavli Institute for the Physics and Mathematics of the Universe
 (WPI), \\The University of Tokyo Institutes for Advanced Study, \\ The
 University of Tokyo, Kashiwa 277-8583, Japan}

}
}

\begin{abstract}
We investigate string solutions in an SU(2) gauge theory with adjoint and fundamental Higgs fields. Using two-dimensional lattice relaxation, we identify a new class of solutions, which we call core-condensed strings
in the parameter region where 
the embedded Abrikosov–Nielsen–Olesen (ANO) strings 
are classically unstable.
These solutions develop a nonvanishing gauge-invariant Higgs condensate localized around the string core, while retaining the same magnetic flux
with the ANO strings. 
Motivated by their rotationally symmetric structure, we construct a radial ansatz that reproduces the lattice solutions and allows us to explore their properties and classical stability.
\end{abstract}
\end{titlepage}
\newpage

\tableofcontents

\clearpage
\section{Introduction}
\label{sec:introduction}

Metastable cosmic strings have recently attracted renewed attention
as a possible source of the stochastic gravitational-wave background
observed by pulsar timing arrays (PTAs)~\cite{NANOGrav:2023gor,EPTA:2023fyk,Reardon:2023gzh,Xu:2023wog}.
Their finite lifetime modifies the duration of gravitational-wave
production and hence the resulting spectrum, potentially providing
a good fit to the PTA observations~\cite{Buchmuller:2021mbb,Buchmuller:2023aus,NANOGrav:2023hvm}.

Motivated by these observations, the realization and cosmological
implications of metastable cosmic strings have been actively
investigated in a variety of settings, including grand unified
theories~\cite{Lazarides:2023ksx,Fu:2023mdu,Lazarides:2023rqf,Afzal:2023kqs,Antusch:2024nqg,Maji:2025thf,Chitose:2025cmt} and
inflationary models~\cite{Buchmuller:2023aus,Maji:2023fhv,Pallis:2024joc,Antusch:2024qpb,Chitose:2024pmz}.
Their high-frequency gravitational-wave
signatures~\cite{Servant:2023tua},
network evolution~\cite{Hu:2025sxv,Tranchedone:2026lav},
and the dynamics of string segments produced by their
decay~\cite{Chitose:2025qyt} have also been investigated.

A particularly simple field-theoretic realization of such
metastable strings is provided by an $\mathrm{SU}(2)$ gauge theory
with a real adjoint scalar and a complex doublet
scalar~\cite{Preskill:1992ck,Shifman:2002yi}.
The vacuum expectation values of these scalars, denoted by $V$
and $v$, respectively, can realize the symmetry-breaking sequence
\begin{align}
    \mathrm{SU}(2)
    \xrightarrow{\,V\,}
    \mathrm{U}(1)
    \xrightarrow{\,v\,}
    1
    \, .
    \label{intro:eq:symmetry-breaking}
\end{align}
The first stage supports magnetic
monopoles~\cite{tHooft:1974kcl,Polyakov:1974ek},
while the second gives rise to Abrikosov--Nielsen--Olesen (ANO)
strings in the effective Abelian
theory~\cite{Abrikosov:1956sx,Nielsen:1973cs}.
The vacuum manifold of the fully broken theory, however, is
$\mathrm{SU}(2)\simeq S^3$, whose first and second homotopy groups
are both trivial.
Neither monopoles nor strings are therefore topologically protected
in the full theory.

The apparent discrepancy between the topological defects supported
at each stage of symmetry breaking and their absence in the full
theory is resolved as follows~\cite{Lazarides:1981fv,Vilenkin:1982hm}.
Monopoles produced during the first stage can serve as endpoints
of cosmic strings formed during the subsequent
$\mathrm{U}(1)$ breaking.
Consequently, monopole--antimonopole pairs become connected by
strings and are confined.
Conversely, cosmic strings formed through the second stage of
symmetry breaking can decay quantum mechanically through the
nucleation of monopole--antimonopole pairs, even if they are
classically stable.
Metastable cosmic strings are therefore naturally expected
in this model.

The quantum decay rate of these strings has traditionally been
estimated using the thin-string
approximation~\cite{Lazarides:1981fv,Vilenkin:1982hm,Preskill:1992ck},
in which both the string and monopole core sizes are neglected.
However, this approximation is not necessarily reliable in the
parameter region relevant for explaining the PTA signal.
Recent studies have therefore revisited the quantum decay process
while accounting for the finite sizes of the string and monopole
cores~\cite{Chitose:2023dam,Domcke:2026xza}.

Such quantum-decay calculations presuppose a classically stable
string background.
A recent analysis of coupled scalar and gauge fluctuations around
the embedded ANO solution in this theory identified regions of
parameter space in which the background possesses negative
modes~\cite{Blasi:2026iyq}
(see also Ref.\,\cite{Chitose:2023dam}).
The existence of these modes raises the question of whether the
string unwinds completely or instead relaxes into a different,
classically stable string configuration.

In this work, we find non-ANO string solutions in this $\mathrm{SU}(2)$ gauge theory  in parts of the parameter space where the embedded ANO string is classically unstable.
These solutions feature a condensate of the nonwinding component
of the fundamental scalar in the string core, accompanied by
nonvanishing charged gauge-field profiles and a deformation
of the adjoint scalar.
The model possesses an accidental global $\mathrm{U}(1)$ symmetry
that remains unbroken in the vacuum and in the
embedded ANO string configuration.
The new string solutions, in contrast, spontaneously
break this symmetry in the string core region,
as signaled by a nonzero gauge-invariant order
parameter localized around the string core.
We refer to these solutions as core-condensed strings.

The core-condensed strings carry the same unit of
gauge-invariant 't~Hooft magnetic flux as the embedded
ANO string, but have lower tensions.
By analyzing their fluctuation spectra, we identify
the parameter regions in which core-condensed strings
provide classically stable alternatives to the
embedded ANO string.

The remainder of this paper is organized as follows.
Section~\ref{sec:model} introduces the model and its
symmetry-breaking structure and reviews the embedded ANO string
and its classical instability.
Section~\ref{sec:new_strings} presents a search for non-ANO
string solutions on the transverse plane, while
Sec.\,\ref{sec:profiles} develops their axisymmetric description.
Section~\ref{sec:nonano-negative-modes} investigates their
classical stability, solution branches, and behavior in the
large-$\beta_S$ limit.
Further details of the symmetry analysis, field equations,
and fluctuation problem are provided in the appendices.

\section{The Model and the Embedded ANO String}
\label{sec:model}

\subsection{Model and parameters}
\label{sec:model-parameters}

We consider an $\mathrm{SU}(2)$ gauge theory with a real adjoint scalar
$\phi^a$ $(a=1,2,3)$ and a complex fundamental scalar $h=(h_1,h_2)^T$.
The Lagrangian is given by
\begin{align}
 \mathcal L =
 -\frac14 F_{\mu\nu}^a F^{a\mu\nu}
 +\frac12(D_\mu\phi^a)(D^\mu\phi^a)
 +(D_\mu h)^\dagger(D^\mu h)
 -V(h,\phi)\, ,
\end{align}
where $A_\mu^a$ denotes the 
$\SU(2)$ gauge field and $F_{\mu\nu}^a$ its field strength.
The covariant derivatives are defined by
\begin{align}
D_\mu\phi^a &=
 \partial_\mu\phi^a
+g\epsilon^{abc}A_\mu^b\phi^c\, ,\\
 D_\mu h &=
 \left(\partial_\mu-\frac{ig}{2}A_\mu^a\sigma^a\right)h\, ,
\end{align}
with $g$ being the gauge coupling constant.
We adopt the scalar potential of
Ref.\,\cite{Shifman:2002yi},
\begin{align}
 V(h,\phi)={}&
 \lambda(h^\dagger h-v^2)^2
+\widetilde\lambda(\phi^a\phi^a-V^2)^2
 +\frac{\gamma}{4}
 \left|(\phi^a\sigma^a-V)h\right|^2\, .
 \label{eq:potential}
\end{align}
The vacuum can be chosen as
\begin{align}
\langle\phi^a\rangle=V\delta^{a3}\, ,
 \qquad
 \langle h\rangle=(v,0)^T\, ,
 \label{eq:vacuum}
\end{align}
realizing the two-step gauge-symmetry breaking
\begin{align}
    \mathrm{SU}(2)
    \xrightarrow{\,V\,}
    \mathrm{U}(1)
    \xrightarrow{\,v\,}
    1
    \, .
\end{align}

The relevant mass parameters are
\begin{align}
 m_W^2=g^2V^2\, ,\qquad
m_Z^2=\frac{g^2v^2}{2}\, ,\qquad
m_{\phi^3}^2=8\widetilde\lambda V^2\, ,\qquad
m_{h_1}^2=4\lambda v^2\, ,\qquad
 m_{h_2}^2=\gamma V^2\, .
 \label{eq:masses}
\end{align}
In Eq.\,\eqref{eq:masses}, $m_Z$ and $m_{h_1}$ are tree-level masses in the fully broken vacuum. The quantities $m_W$, $m_{\phi^3}$, and $m_{h_2}$ are reference mass parameters used to define the dimensionless ratios below. The corresponding physical squared masses are $m_W^2+m_Z^2$ for the charged gauge bosons, $m_{\phi^3}^2+\gamma v^2/2$ for the neutral adjoint scalar, and $m_{h_2}^2+\gamma v^2/2$ for the physical charged scalar. The latter is a mixture of $h_2$ and the charged adjoint fluctuation.
Following Ref.\,\cite{Blasi:2026iyq}, we introduce the dimensionless
parameters
\begin{align}
 \eta=\frac{m_W^2}{m_Z^2}=\frac{2V^2}{v^2}\,,
 \qquad
 \alpha=\frac{m_{h_2}^2}{m_Z^2}\, ,
 \qquad
\beta_S=\frac{m_{h_1}^2}{m_Z^2}\, ,
 \qquad
\beta_M=\frac{m_{\phi^3}^2}{m_W^2}\, .
 \label{eq:parameters}
\end{align}
We discuss the global symmetries of this potential and its relation
to the most general renormalizable scalar potential
in Appendix~\ref{app:symmetry}.

Although the model contains six independent parameters,
$g$, $\lambda$, $\widetilde\lambda$, $\gamma$, $v$, and $V$,
the dimensionless string configurations and their classical linear
stability depend only on the four combinations in
Eq.\,\eqref{eq:parameters}.
Indeed, after expressing coordinates and fields in units of
$m_Z^{-1}$ and $v$, respectively, the remaining dependence on $g$
appears only as an overall factor $g^{-2}$ in the action and therefore
does not affect the classical equations of motion.
Physical values of the string tension and monopole mass additionally
require the two remaining parameters, which may conveniently be chosen
as $g$ and $v$.
At fixed $(\eta,\alpha,\beta_S,\beta_M)$, the tension scales as
$\mu\propto v^2$, while the monopole mass scales as
$M_{\mathrm{mon}}\propto V/g$, with
\begin{align}
 \frac{V}{v}=\sqrt{\frac{\eta}{2}}\, .
\end{align}

\subsection{Global symmetry and topology}
\label{sec:model-symmetry-topology}

An important feature of this model is an exact global
$\mathrm{U}(1)_h$ symmetry,
\begin{align}
 h\to e^{i\omega}h\, ,
 \qquad
 \phi^a\to\phi^a\, .
 \label{eq:global_u1}
\end{align}
Although the fundamental scalar $h$ has a nonzero vacuum expectation
value, this symmetry remains unbroken in the vacuum, since its action
can be compensated by an $\mathrm{SU}(2)$ gauge transformation.

In Appendix~\ref{app:symmetry}, we show that the most general renormalizable scalar potential for this field content admits a global $\mathrm{U}(1)$ symmetry, as does the potential in Eq.\,\eqref{eq:potential}. 
We also show that a custodial rotation can eliminate the term $h^T(i\sigma^2)(\phi^a\sigma^a)h$ without loss of generality.

A useful gauge-invariant operator charged under the global symmetry is
\begin{align}
 \mathcal O
 =h^T(i\sigma^2)(\phi^a\sigma^a)h\, ,
 \qquad
 \mathcal O\to e^{2i\omega}\mathcal O\, .
 \label{eq:order_parameter}
\end{align}
It vanishes in the vacuum but can become nonzero inside a string core.
We will use this operator to characterize the non-ANO string solutions
studied below.

The symmetry-breaking pattern also admits a useful topological
interpretation, which is particularly transparent when the two breaking
scales are well separated, $V\gg v$.
At the first stage, the adjoint condensate breaks
$\mathrm{SU}(2)$ to $\mathrm{U}(1)$.
The corresponding vacuum manifold satisfies
\begin{align}
 \mathrm{SU}(2)/\mathrm{U}(1)
 \simeq S^2\, ,
 \qquad
 \pi_2(S^2)=\mathbb Z\,,
 \label{eq:model-monopole-topology}
\end{align}
and therefore supports 't Hooft--Polyakov monopoles~\cite{tHooft:1974kcl,Polyakov:1974ek}.
At the second stage, the doublet condensate completely breaks the
remaining gauge $\mathrm{U}(1)$.
In the corresponding low-energy Abelian description, the nontrivial
winding classified by $\pi_1(\mathrm{U}(1))=\mathbb Z$ gives rise to
ANO strings.

Once both condensates are present, however, the vacuum manifold of the
full gauge breaking is
\begin{align}
 &\mathcal M_{\mathrm{full}}
 =\mathrm{SU}(2)\simeq S^3\, ,
 \nonumber\\
 &\pi_1(\mathcal M_{\mathrm{full}})
 =\pi_2(\mathcal M_{\mathrm{full}})=0\, .
 \label{eq:model-full-topology}
\end{align}
Thus neither the monopoles nor the strings retain absolute topological
protection in the fully broken theory.

With our normalization, a unit-winding string carries magnetic flux of
magnitude $4\pi/g$, equal to that of a unit monopole.
Consequently, monopoles become endpoints of strings, with their
magnetic flux confined inside the strings.
Even a classically stable string can therefore break through quantum
nucleation of a monopole--antimonopole pair.
The pair forms the endpoints of an expanding string-free segment,
allowing the string to decay
\cite{Preskill:1992ck,Chitose:2023dam,Chitose:2025cmt}.
Such strings are therefore metastable in the quantum theory.
The non-ANO solutions studied below share the same asymptotic vacuum
structure and acquire no additional topological protection from their
core condensate.

In this work, we focus on static string solutions and their classical
linear stability.
Monopole configurations and dynamics, as well as the calculation of
quantum string-breaking rates, are beyond our scope.
We refer the reader to
Refs.\,\cite{Chitose:2023dam,Chitose:2025cmt,Domcke:2026xza,Chitose:2025qyt}
for detailed discussions of monopoles, their attachment to strings,
and the associated decay processes.

Before proceeding, we briefly compare the present model with the standard models for electroweak strings~\cite{Vachaspati:1992fi} and semilocal strings~\cite{Vachaspati:1991dz}. The main distinction is the presence of the adjoint scalar $\phi^a$ in the present model. Its vacuum expectation value breaks $\mathrm{SU}(2)$ to $\mathrm{U}(1)$ at the first stage of symmetry breaking. In both the electroweak and semilocal string models, the scalar sector consists of a single doublet. 
Besides, the electroweak model gauges both $\mathrm{SU}(2)_L$ and $\mathrm{U}(1)_Y$, whereas the semilocal model gauges only $\mathrm{U}(1)$ and has a global $\mathrm{SU}(2)$ symmetry. 
As we show below, the adjoint scalar plays important roles in the existence and classical stability of strings with a core condensate.
\subsection{The embedded ANO string}
\label{ano:sec:embedded}
In preparation for our discussion of core-condensed strings, we summarize the embedded ANO solution, which serves as our reference configuration.

Let us consider the vacuum where the
adjoint field is frozen to
\begin{align}
 \phi^a=V\delta^{3a}\, .
\end{align}
The low-energy theory then reduces to an Abelian Higgs model for the
first component of the doublet,
\begin{align}
 D_\mu h_1
 &=
 \left(\partial_\mu-\frac{ig}{2}A_\mu^3\right)h_1\, .
 \label{ano:eq:abelian-derivative}
\end{align}
The second component $h_2$ acquires a mass contribution
from the $\gamma$ term in the scalar potential.
Setting $h_2=A_\mu^{1,2}=0$ defines an Abelian
subsector of the full theory.

For a static, straight string along the $z$ direction, we use physical
cylindrical coordinates $(\rho,\theta,z)$ and introduce the
dimensionless radius
\begin{align}
 r=m_Z\rho\, .
 \label{ano:eq:units}
\end{align}
The unit-winding ansatz is
\begin{align}
 h(\rho,\theta)
=
 v
 \begin{pmatrix}
 f(r)e^{i\theta} \\
 0
 \end{pmatrix}\, ,\qquad
 A^3_\theta
 =\frac{2}{g}Z(r)\, ,
 \qquad
 A^3_\rho=0\, ,
 \qquad
A^{1,2}_\mu=A^3_0=A^3_z=0\, .
 \label{ano:eq:gauge-ansatz}
\end{align}
Equivalently, the gauge one-form is
\begin{align}
 A^3=\frac{2}{g}Z(r)\,d\theta\, .
\end{align}
The real profiles satisfy
\begin{align}
 f(0)=0\, ,
 \qquad
 Z(0)=0\, ,
\qquad
 f(\infty)=1\, ,
\qquad 
 Z(\infty)=1\, .
 \label{ano:eq:boundary}
\end{align}
Cartesian regularity further requires
\begin{align}
 f(r)=f_1r+O(r^3)\,,
 \qquad
 Z(r)=z_2r^2+O(r^4)
\end{align}
near the origin.

Importantly, this configuration is not merely an approximation valid
in the hierarchical limit, but defines an exact embedding of the ANO
solution into the full theory.
On the above ansatz,
\begin{align}
 D_\mu\phi^a=0\, ,\qquad
 \phi^a\phi^a-V^2=0\, ,\qquad
  (\phi^a\sigma^a-V)h=0\, .
 \label{ano:eq:vanishing-terms}
\end{align}
Thus the adjoint kinetic and potential terms and the portal interaction
have vanishing first variations on this configuration.
The equations for $h_2$ and $A_\mu^{1,2}$ are also unsourced.
Consequently, any solution of the remaining Abelian equations gives an
exact embedded solution of the full theory.

Since the charged gauge fields vanish, the magnetic field is
\begin{align}
 F^3_{xy}
 &=
 \frac{2m_Z^2}{g}\frac{Z'}{r}\,,
 \label{ano:eq:magnetic-field}
\end{align}
and its flux is
\begin{align}
 \Phi_{\mathrm{ANO}}
 &\equiv
 \int d^2x\,F^3_{xy}
 =
 \frac{4\pi}{g}
 \bigl[Z(\infty)-Z(0)\bigr]
 =
 \frac{4\pi}{g}\,.
 \label{ano:eq:flux}
\end{align}
Here and below, a prime denotes $d/dr$.
The magnitude of this flux equals one unit of the monopole magnetic
charge associated with the breaking
$\mathrm{SU}(2)\to\mathrm{U}(1)$, in agreement with the topological
picture described above.

Substituting the ansatz into the energy per unit length gives
\begin{align}
 \mu_{\mathrm{ANO}}
 &=
 2\pi v^2 T_{\mathrm{ANO}}\,,
 \label{ano:eq:physical-tension}
 \\
 T_{\mathrm{ANO}}
 &=
 \int_0^\infty r\,dr\,
 \left[
 f'^2
 +\frac{(1-Z)^2f^2}{r^2}
 +\frac{Z'^2}{r^2}
 +\frac{\beta_S}{4}(f^2-1)^2
 \right]\,.
 \label{ano:eq:tension}
\end{align}
Varying $f$ and $Z$ yields
\begin{align}
 0
 &=
 f''+\frac{f'}{r}
 -\frac{(1-Z)^2}{r^2}f
 -\frac{\beta_S}{2}(f^2-1)f\,,
 \label{ano:eq:scalar-equation}
 \\
 0
 &=
 Z''-\frac{Z'}{r}
 +f^2(1-Z)\,.
 \label{ano:eq:gauge-equation}
\end{align}
Together with Eq.~\eqref{ano:eq:boundary}, these equations determine
the ANO profiles.
In units of $m_Z^{-1}$, both the profiles and the normalized tension
depend only on $\beta_S$, and are independent of
$\alpha$, $\eta$, and $\beta_M$.

For $\beta_S=1$, 
the normalized tension is given by
$T_{\mathrm{ANO}}=1$~\cite{Bogomolny:1975de}.
More generally, the tension depends on $\beta_S$ (see Ref.\,\cite{Chitose:2023dam}), 
with the leading asymptotic behavior~\cite{Shifman:2002yi}
\begin{align}
 T_{\mathrm{ANO}}(\beta_S)
 \sim
 \begin{cases}
 \displaystyle
 \frac{2}{\ln(1/\beta_S)}
 & (\beta_S\ll1)\,,
 \\[10pt]
 \displaystyle
 \frac12\ln\beta_S
 & (\beta_S\gg1)\,.
 \end{cases}
 \label{ano:eq:asymptotic-tensions}
\end{align}

\subsection{Classical stability of the embedded string}
\label{ano:subsec:instability}

The fact that the ANO solution is an exact solution of the full theory
does not imply that it is classically stable against fluctuations in
the additional non-Abelian field directions.
Ref.\,\cite{Blasi:2026iyq} investigated its classical stability by
considering fluctuations in the charged sector,
\begin{align}
 \delta\Psi_{\mathrm{ch}}
 &=
 \left(
 \delta h_2,\,
 \delta\phi^-,\,
 \delta A^-_x,\,
 \delta A^-_y
 \right)^T\,,
 \label{ano:eq:unstable-sector}
\end{align}
and its complex conjugate, where
\begin{align}
 \delta\phi^-=
 \frac{\delta\phi^1+i\delta\phi^2}{\sqrt{2}}\,,
 \qquad
 \delta A^-_\mu=
 \frac{\delta A^1_\mu+i\delta A^2_\mu}{\sqrt{2}}\,.
\end{align}
By expanding the action to quadratic order around the embedded ANO
background, one obtains the fluctuation Hessian whose negative
eigenvalues signal classical instabilities.
In particular, the unstable mode that appears across the stability
boundary contains a nonwinding fluctuation of $h_2$.

The analysis of Ref.\,\cite{Blasi:2026iyq} shows that increasing
$\beta_S$, corresponding to a larger $\lambda$, or decreasing
$\alpha$, corresponding to a lighter $h_2$, tends to destabilize the
embedded ANO string.
A smaller $\eta$, and hence a smaller hierarchy between the two
symmetry-breaking scales, also favors the instability.
In contrast, the stability boundary is independent of $\beta_M$.
For fixed $\alpha$, the unstable mode is dominated by the
$\delta h_2$ fluctuation at large $\eta$, whereas charged gauge-field
fluctuations become increasingly important at smaller $\eta$.

We have reproduced the stability boundary over the
parameter range investigated in Ref.\,\cite{Blasi:2026iyq}; see
Fig.\,\ref{fig:nonano-stability-boundaries}.
This instability of the embedded ANO string motivates the search,
carried out in the following sections, for non-ANO string solutions
with a nonzero condensate of the second Higgs component in the string
core.

\section{Cosmic String Beyond the ANO Ansatz}
\label{sec:new_strings}

As reviewed in the previous section, the embedded ANO string
can develop a classical instability involving fluctuations
outside the Abelian subsector. While the linear analysis
identifies the unstable directions, it does not determine
the nonlinear configurations that emerge beyond the
instability.

To explore such configurations, we minimize the static energy
on a two-dimensional lattice without imposing rotational
symmetry or restricting the fields to the ANO ansatz.
We first describe the lattice formulation and then present
the resulting string solutions.

\subsection{Two-dimensional lattice formulation}
\label{subsec:lattice}

We consider static string configurations that are
translationally invariant along the $z$ direction and
carry no electric charge or longitudinal current.
For time-independent fields, the Gauss-law constraint,
together with vanishing temporal gauge fields at spatial
infinity, implies $A_t^a=0$.
We also set $A_z^a=0$ and allow all components of the
scalar fields and the transverse gauge fields $A_{x,y}^a$
to vary over the $(x,y)$ plane.
For configurations independent of the longitudinal coordinate, the energy contributions involving $A_z^a$ are nonnegative and are minimized by $A_z^a=0$.

The energy per unit length is
\begin{align}
 \mu=\int d^2x\,\bigg[
 &\frac12 F_{xy}^a F_{xy}^a
 +(D_i h)^\dagger(D_i h)
+\frac12(D_i\phi^a)(D_i\phi^a)
 +V(h,\phi)-V_{\mathrm{vac}}
 \bigg] \,,
 \label{eq:string_energy}
\end{align}
where $i=x,y$, with summation over the transverse
directions understood.

We discretize the transverse plane on an $N\times N$
square lattice with spacing $\ell$.
The scalar fields are defined at lattice sites
${\mathbf{n}}$, while the gauge fields are represented
by link variables $U_{{\mathbf{n}},i}\in\mathrm{SU}(2)$,
\begin{align}
 U_{{\mathbf{n}},i}
 \simeq
 \exp\left[
 -\frac{ig\ell}{2}
 A_i^a({\bf x}_{\mathbf{n}})\sigma^a
 \right] \, .
\end{align}
Introducing
\begin{align}
 \Phi_{\mathbf{n}}=\phi_{\mathbf{n}}^a\sigma^a \, ,
\end{align}
we define the covariant forward differences
\begin{align}
 \Delta_i h_{\mathbf{n}}
 &=U_{{\mathbf{n}},i}h_{{\mathbf{n}}+\hat i}
   -h_{\mathbf{n}} \, ,
 \\
 \Delta_i\Phi_{\mathbf{n}}
 &=U_{{\mathbf{n}},i}
   \Phi_{{\mathbf{n}}+\hat i}
   U_{{\mathbf{n}},i}^\dagger
   -\Phi_{\mathbf{n}} \, .
\end{align}
The gauge-field contribution is discretized using
the plaquette~\cite{Wilson:1974sk}
\begin{align}
 U_{\square,{\mathbf{n}}}
 =
 U_{{\mathbf{n}},x}
 U_{{\mathbf{n}}+\hat x,y}
 U_{{\mathbf{n}}+\hat y,x}^\dagger
 U_{{\mathbf{n}},y}^\dagger \, .
\end{align}
The resulting lattice energy is
\begin{align}
 \mu_{\mathrm{lat}}={}&
 \frac{4}{g^2\ell^2}
 \sum_{\mathbf n}
 \left(
 1-\frac12\operatorname{ReTr}U_{\square,\mathbf n}
 \right)
+\sum_{\mathbf n,i}
 \left[
 |\Delta_i h_{\mathbf n}|^2
 +\frac14\operatorname{Tr}
 \bigl((\Delta_i\Phi_{\mathbf n})^2\bigr)
 \right]
+\ell^2\sum_{\mathbf n}
 \left[V(h_{\mathbf n},\phi_{\mathbf n})-V_{\mathrm{vac}}\right]
 \, .
 \label{eq:lattice_energy}
\end{align}

This discretization preserves local $\mathrm{SU}(2)$
gauge invariance and reproduces
Eq.~\eqref{eq:string_energy} in the continuum limit.
At the outer boundary, we fix the fields to
the asymptotic unit-winding ANO configuration
introduced in Sec.\,\ref{ano:sec:embedded},
\begin{align}
 h\to
 v\begin{pmatrix}e^{i\theta}\\0\end{pmatrix}\ ,
 \qquad
 \phi^a\to V\delta^{a3}\, ,
 \qquad
 A_i^3\to\frac{2}{g}\partial_i\theta \, ,
 \label{eq:lattice_bc}
\end{align}
with $A_i^{1,2}\to0$.
The boundary link variables are chosen consistently
with these asymptotic fields.
These boundary conditions fix the asymptotic
ANO configuration on the finite lattice.
They do not, however, impose a topologically
conserved winding number, since
$\pi_1(\mathrm{SU}(2))=0$.
We therefore search for local minima of the energy
functional in the full gauge theory,
rather than restricting the configurations
to a topologically protected string sector.
In fact, these boundary conditions also admit a pure-gauge vacuum configuration with vanishing energy, since the boundary winding can be smoothly extended into the interior through $\mathrm{SU}(2)$. Thus, the imposed boundary conditions do not prevent the string from unwinding.

We first obtain the embedded ANO solution by minimizing
the energy within the Abelian ansatz.
Since this configuration is also a stationary point
of the full energy functional, we introduce
perturbations in the scalar and gauge-field components
outside the ANO subsector before performing the full
relaxation.
All field components, except those fixed at the
boundary, are subsequently varied to minimize
Eq.\,\eqref{eq:lattice_energy}.
Here, no rotational symmetry is imposed during
this minimization. The procedure therefore allows
nontrivial angular dependence and non-Abelian field
configurations.

\subsection{New string configurations}
\label{subsec:new_solution}

In the parameter region where the embedded ANO string
becomes unstable, the two-dimensional relaxation leads
to a distinct class of stationary configurations with
lower string tension.

\begin{figure}
 \centering
 \includegraphics[width=\linewidth]
 {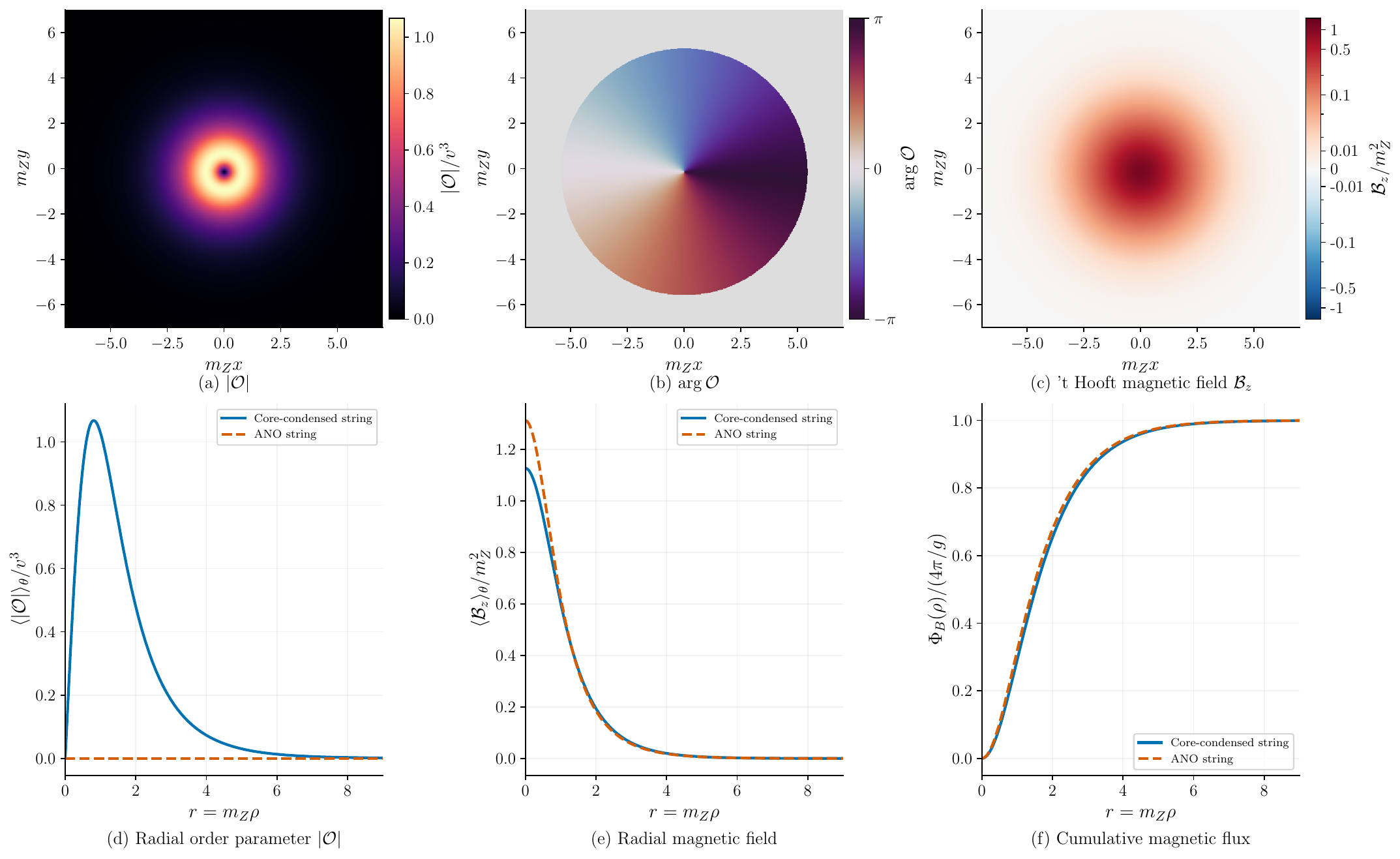}
 \caption{
 Structure of a new string solution obtained by
 relaxation on a two-dimensional lattice.
 We take $\alpha=0.5$, $\eta=5$, 
 $\beta_S=7.92$ and $\beta_M=1$, with an $N\times N$ lattice,
 $N=1001$, and spacing $\ell=0.025m_Z^{-1}$.
 The upper panels show
 (a) the magnitude of the gauge-invariant
 order parameter $|\mathcal O|$,
 (b) its phase $\arg\mathcal O$, and
 (c) the 't Hooft magnetic field $\mathcal B_z$.
The phase is masked in regions where
$|\mathcal O|<0.02\max_{\boldsymbol{x}}|\mathcal O(\boldsymbol{x})$.
 The lower panels show
 (d) the azimuthally averaged order parameter
 $\langle|\mathcal O|\rangle_\theta$,
 (e) the averaged magnetic field
 $\langle\mathcal B_z\rangle_\theta$, and
 (f) the cumulative magnetic flux normalized
 by $4\pi/g$.
 The magnetic profiles of the embedded ANO
 string are shown for comparison.
 }
 \label{fig:new_string}
\end{figure}

A representative configuration is shown in
Fig.\,\ref{fig:new_string}, for
$\alpha=0.5$, $\eta=5$, $\beta_S=7.92$ and $\beta_M=1$.
For this parameter point, we find
\begin{align}
 \frac{\mu_{\mathrm{new}}}{\mu_{\mathrm{ANO}}}
 \simeq 0.95 \, ,
 \label{eq:new_tension_example}
\end{align}
corresponding to a reduction in the string tension
of approximately $5\%$.

The new string configuration is characterized by a nonzero
gauge-invariant order parameter $\mathcal O$,
defined in Eq.~\eqref{eq:order_parameter},
which signals the spontaneous breaking of the global
$\mathrm{U}(1)_h$ symmetry by the  string
configuration.
As shown in Fig.~\ref{fig:new_string}(a),
its magnitude is localized around the string core
and exhibits an approximately circular profile.
In contrast, $\mathcal O$ vanishes identically
for the embedded ANO string.
The phase of $\mathcal O$, shown in
Fig.~\ref{fig:new_string}(b), winds once around
the string center.

We identify the center $\boldsymbol{x}_c$ of the
core-condensed string as the isolated zero of
$\mathcal O$ around which its phase has unit winding.
On the lattice, its position is determined by
interpolating the complex field $\mathcal O$
near the string core.

We introduce polar coordinates $(\rho,\theta)$
centered at $\boldsymbol{x}_c$, where
$\rho=|\boldsymbol{x}-\boldsymbol{x}_c|$.
As in Sec.\,\ref{ano:sec:embedded}, we use the
dimensionless radial coordinate $r=m_Z\rho$.
The numerical configuration of the order parameter
is approximately described by
\begin{align}
 \mathcal O(r,\theta)
 \simeq f_{\mathcal O}(r)e^{i(\theta+\theta_0)}
 \, ,
 \label{eq:order_angular}
\end{align}
where $f_{\mathcal O}(r)$ is a real radial profile
and $\theta_0$ is a constant phase.
This behavior suggests that the new solution
possesses a rotationally equivariant structure,
in which spatial rotations are accompanied
by global $\mathrm{U}(1)_h$ transformations.
To characterize the radial structure of the string,
we define the azimuthal average of a local observable
$X$ as
\begin{align}
 \langle X\rangle_\theta(r)
 \equiv
 \frac{1}{2\pi}\int_0^{2\pi}
 d\theta\,X(r,\theta)\, .
 \label{eq:angular_average}
\end{align}

For the magnetic structure of the
new string configuration, we introduce the gauge-invariant
't~Hooft tensor~\cite{tHooft:1974kcl}
\begin{align}
 \mathcal F_{ij}
 ={}&
 \widehat\phi^a F_{ij}^a
 -\frac{1}{g}\epsilon^{abc}
 \widehat\phi^a
 (D_i\widehat\phi)^b
 (D_j\widehat\phi)^c \, ,
 \qquad \widehat\phi^a
 =\frac{\phi^a}{|\phi|} \, ,
 \label{eq:thooft_tensor}
\end{align}
where the normalized adjoint field is defined
wherever $|\phi|\neq0$.
We denote the magnetic field along the string
by $\mathcal B_z=\mathcal F_{xy}$.
For the embedded ANO solution, this reduces to
$\mathcal B_z=F_{xy}^3$.

The 't Hooft magnetic field is evaluated using
a gauge-invariant lattice discretization.
We extract the non-Abelian field strength from
the logarithm of the SU(2) plaquette and construct
the covariant derivatives of the normalized
adjoint Higgs field using the link variables.
These quantities are combined according to
Eq.~\eqref{eq:thooft_tensor}.
The magnetic flux is obtained by summing this
observable over the plaquettes.

As shown in Fig.~\ref{fig:new_string}(c),
the magnetic field of the new solution is also
approximately rotationally symmetric.
The azimuthally averaged magnetic field
$\langle\mathcal B_z\rangle_\theta$ is compared
with that of the embedded ANO string in
Fig.~\ref{fig:new_string}(e).
The field is weaker near the center and
distributed over a somewhat broader region
than in the ANO solution.

Nevertheless, the cumulative magnetic flux,
\begin{align}
 \Phi_B(\rho)
 =
 \int_{|\boldsymbol{x} - \boldsymbol{x}_c|<\rho}d^2x\,
 \mathcal B_z({\boldsymbol{x}}) \,,
 \label{eq:cumulative_flux}
\end{align}
approaches a value close to $4\pi/g$, as shown
in Fig.\,\ref{fig:new_string}(f).
Thus, the new string carries approximately the
same total magnetic flux as the embedded ANO
string, despite the modified structure of its
Higgs condensate and magnetic field.

\subsection{Dependence on initial configurations}
\label{subsec:initial_conditions}

\begin{figure}
 \centering
 \includegraphics[width=\linewidth]
 {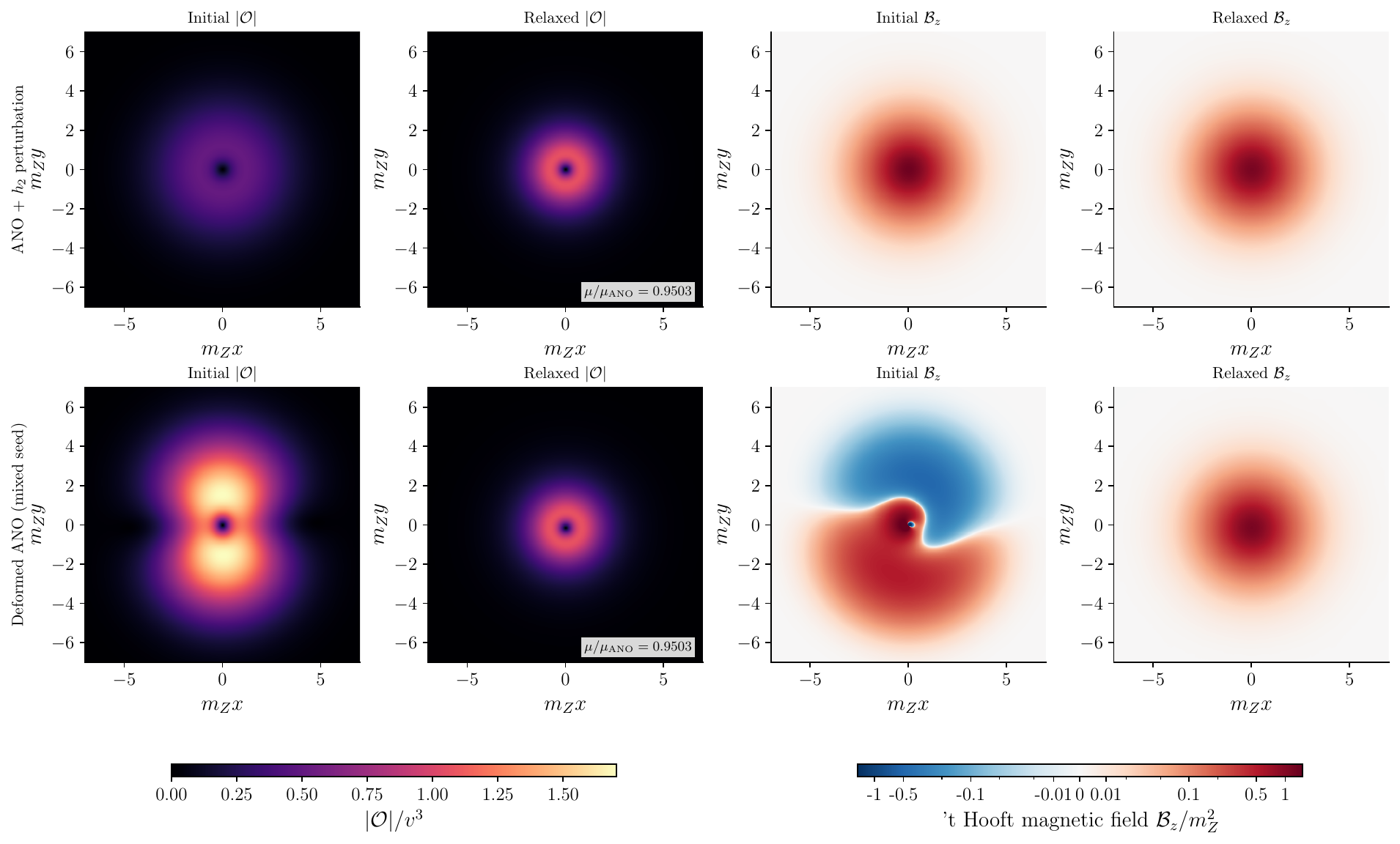}
 \caption{
 Relaxation from two different initial configurations
 on the two-dimensional lattice.
 The upper row starts from an embedded ANO string with
 a small perturbation in the $h_2$ component,
 while the lower row starts from a more strongly
 deformed ANO configuration involving both
 scalar and gauge fields.
 For each initial condition, we show
 $|\mathcal O|$ and the 't~Hooft magnetic field
 $\mathcal B_z$ before and after relaxation.
 The parameters and lattice setup are the same
 as in Fig.~\ref{fig:new_string}.
 Both configurations relax to nearly identical
 final profiles with string tensions approximately
 $5\%$ below that of the embedded ANO string.
 }
 \label{fig:relaxation}
\end{figure}

We also examine the dependence of the relaxation
on the initial configuration.
Figure~\ref{fig:relaxation} compares two examples:
an ANO string with a small perturbation in $h_2$,
and a more strongly deformed ANO configuration
with perturbations in both scalar and gauge fields.

Despite the differences between the initial
configurations, both relaxations lead to nearly
identical final tensions and gauge-invariant
field profiles.
For the two initial conditions, the resulting
tensions satisfy Eq.\,\eqref{eq:new_tension_example},
with agreement at the level of the numerical
minimization accuracy.
In particular, the resulting configurations
exhibit approximately rotationally symmetric
distributions of $|\mathcal O|$ and
$\mathcal B_z$, although no such symmetry
is imposed during the minimization.

These results suggest that the observed structure
is not specific to a particular perturbation
of the embedded ANO string.
Together with the simple angular dependence
in Eq.\,\eqref{eq:order_angular}, this motivates a rotationally equivariant ansatz for the new string solutions.

In the following section, we investigate whether
the solutions found on the two-dimensional lattice
can be reproduced by a set of radial profile
functions.

\section{Core-Condensed String Configurations}
\label{sec:profiles}
In this section, we discuss configurations with winding along the
$\mathrm{U}(1)$ gauge  direction that reproduce the core-condensed string
configurations observed in two-dimensional lattice simulations.
We again consider a straight string extending along the $z$-axis and introduce
radial profile functions 
in the cylindrical coordinates  $(\rho,\theta,z)$.

We further restrict our analysis to configurations in which
the energy density profile and magnetic flux distribution
are rotationally symmetric about the $z$-axis.
This restriction is motivated by the results of our
two-dimensional lattice simulations, as well as the finding
of Ref.\,\cite{Blasi:2026iyq} that the negative modes of the fluctuation
Hessian belong to the zero-angular-momentum sector. 

\subsection{Field ansatz and the adjoint profile}
\label{na:subsec:ansatz}

A useful representation of the unit-winding non-ANO configurations is
\begin{alignat}{2}
    &h(\rho,\theta)
=v\begin{pmatrix}f(r)e^{i\theta}\\[2pt]
    s(r)\end{pmatrix}
    \, , &&\qquad
\bigl(\phi^1,\phi^2,\phi^3\bigr)
=V \bigl(0,0,\Phi(r)\bigr)
    \, ,
\\
  & \begin{pmatrix}
        A^1_{\rho}\\[3pt]
    A^2_{\rho}\\[3pt]A^3_{\rho}
    \end{pmatrix}
   =\frac{2m_Z}{g}U(r)
\begin{pmatrix}\sin\theta\\[3pt]\cos\theta\\[3pt]0\end{pmatrix}
    \, , && \qquad
    \begin{pmatrix}
A^1_{\theta}\\[3pt]A^2_{\theta}\\[3pt]A^3_{\theta}
    \end{pmatrix}
    =\frac{2}{g}
\begin{pmatrix}B(r)\cos\theta\\[3pt]-B(r)\sin\theta\\[3pt]Z(r)\end{pmatrix}
    \, .
\label{na:eq:gauge-ansatz}
\end{alignat}
All six profiles $f,s,\Phi,Z,B,U$ are real. 
The gauge 
one-form is
$A^a=A^a_{\rho}\,d\rho+A^a_{\theta}\,d\theta$, which corresponds to
\begin{align}
    A_x^a = A_\rho^a \cos\theta - \frac{1}{\rho} A_\theta^a \sin\theta\, , \qquad 
     A_y^a = A_\rho^a \sin\theta + \frac{1}{\rho} A_\theta^a \cos\theta\, , 
 \label{eq: Ax Ay}
\end{align}
in the Cartesian. 
The condition $\phi^1=\phi^2=0$ fixes the orientation of the adjoint
scalar, not its magnitude. 
We take $\Phi(r)>0$ in the following. 
The ansatz is a representative of the branch under
consideration, rather than the most general rotationally symmetric configuration.

Smoothness in Cartesian coordinates requires the near-origin behavior
\begin{alignat}{2}
&f(r)=f_1r+O(r^3)
    \, , &&
    \qquad s(r)=q+s_2r^2+O(r^4)
    \, ,
\label{na:eq:origin-fs}
    \\
&\Phi(r)=\Phi_0+\Phi_2r^2+O(r^4)
    \, , 
    &&\qquad Z(r)=z_2r^2+O(r^4)
    \, ,
\label{na:eq:origin-PhiZ}
    \\
&B(r)=b_1r+O(r^3)
    \, , &&\qquad
    U(r)=b_1+O(r^2)
    \, .
    \label{na:eq:origin-BU}
\end{alignat}
In particular, $B(r)$ starts linearly and $U(0)=B'(0)=b_1$ 
guarantees the 
angle-dependence of the Cartesian
charged gauge fields in Eq.\,\eqref{eq: Ax Ay} vanishes as
$O(r^2)$ at the origin.

With $A_\mu^\pm=(A_\mu^1\mp iA_\mu^2)/\sqrt{2}$, the charged fields are
\begin{align}
    A^+_{\rho}
    &=-\frac{i\sqrt{2}m_Z}{g}U(r)e^{i\theta}
    \, , \qquad
    A^+_{\theta}
    =\frac{\sqrt{2}}{g}B(r)e^{i\theta}
    \, , \qquad
    A^-_\mu=(A^+_\mu)^*
    \, .    \label{na:eq:charged-fields}
\end{align}
The global $\mathrm{U}(1)_h$ symmetry, combined with a constant gauge
transformation that leaves $h_1$ unchanged, generates a
one-parameter family of solutions with the same tension,
\begin{align}
    h_2\to e^{i\chi}h_2
    \, , \qquad
    A_\mu^+\to e^{-i\chi}A_\mu^+
    \, .
    \label{eq: phase shift}
\end{align}
Here $\chi$ is a constant phase parameter, and the real-profile
ansatz corresponds to $\chi=0$.
Accordingly, the core-condensed string possesses three symmetry-generated
zero modes, corresponding to translations in the two transverse
directions and to the shift of the phase modulus $\chi$.
A rotation about the string axis is equivalent, up to a gauge
transformation, to a shift of $\chi$ and therefore does not yield
an additional independent zero mode.

\subsection{Equation of motion and boundary conditions}
\label{na:subsec:boundary}
The string tension and the normalized energy density is given in Appendix~\,\ref{sec: tension of non ANO},
\begin{align}
  \mu_{\mathrm{c.c.}}= 2\pi v^2T_{\mathrm{c.c.}}=2\pi v^2\int_0^\infty r\,dr\,\mathcal E(r)
    \, ,
    \label{eq:nonano:T}
\end{align}
where $\mathcal E(r)$
is given in Eq.\,\eqref{eq:nonano:energy-density}.
By taking the functional variation of 
 $T_{\mathrm{c.c.}}$ 
 with respect to the profile functions, we obtain the following equations of motion, 
\begin{align}
    0={}&f''+\frac{f'}r-U^2f
       -\left(U'+\frac Ur\right)s-2Us'
       -\frac{\bigl[(1-Z)^2+B^2\bigr]f-Bs}{r^2}
       -\mathcal X_f
    \, ,
    \label{na:eq:expanded-f}
    \\
    0={}&s''+\frac{s'}r-U^2s
       +\left(U'+\frac Ur\right)f+2Uf'
       -\frac{(Z^2+B^2)s-Bf}{r^2}
       -\mathcal X_s
    \, ,
    \label{na:eq:expanded-s}
    \\
    0={}&\Phi''+\frac{\Phi'}r
       -4\Phi\left(U^2+\frac{B^2}{r^2}\right)
       -\mathcal X_\Phi
    \, ,
    \label{na:eq:expanded-Phi}
    \\
    0={}&B''-\frac{B'}r
       +(2Z-1)\left(U'-\frac Ur\right)+4UZ'
       -\left(f^2+s^2+\eta\Phi^2+4U^2\right)B+fs
    \, ,
    \label{na:eq:expanded-B}
    \\
    0={}&Z''-\frac{Z'}r-4UB'
       -2B\left(U'-\frac Ur\right)
       +(1-Z)f^2-Zs^2-2(2Z-1)U^2
    \, .
    \label{na:eq:expanded-Z}
\end{align}
For the dimensionless adjoint profile, define
\begin{align}
    &\mathcal X_f   =\frac{\beta_S}{2}f(f^2+s^2-1)
       +\frac{\alpha}{4}(\Phi-1)^2f
    \, ,
    \label{na:eq:force-f}
    \\
    &\mathcal X_s
      =\frac{\beta_S}{2}s(f^2+s^2-1)
       +\frac{\alpha}{4}(\Phi+1)^2s
    \, ,
    \label{na:eq:force-s}
    \\
    &\mathcal X_\Phi
     =\frac{\beta_M\eta}{2}\,\Phi(\Phi^2-1)
       +\frac{\alpha}{\eta}
        \left[(\Phi-1)f^2+(\Phi+1)s^2\right]
    \, .
    \label{na:eq:force-Phi}
\end{align}

Within this static ansatz, $\mathcal{E}(r)$  contains $U$ but not $U'$.
Thus, the variation of  $\mathcal{E}(r)$  with respect to $U$ gives the algebraic equation,
which can be solved as
\begin{align}
 U
    &=\frac{
        sf'-fs'-\bigl[(2Z-1)B'-2BZ'\bigr]/r^2
      }{\mathcal A}\, , \qquad
    \mathcal A
=f^2+s^2+\eta\Phi^2
      +\frac{(2Z-1)^2+4B^2}{r^2}
    \, .
\label{eq:nonano:U-solution}
\end{align}
For $\Phi>0$, $\mathcal A$ is positive at every $r>0$.
Eliminating $U$ before
varying those profiles gives the same stationary equations.
Note that the solutions of Eqs.\,\eqref{na:eq:expanded-f}-\eqref{na:eq:force-Phi}  and 
\eqref{eq:nonano:U-solution} also satisfy the full Euler–Lagrange equations.

We impose the following independent boundary conditions at the origin and at infinity,
\begin{alignat}{2}
    &f(0)=Z(0)=B(0)=0
    \, , 
    && \qquad s'(0)=\Phi'(0)=0
    \, ,
    \label{na:eq:bc-origin}
    \\
    &f(\infty)=1
    \, , &&\qquad
    s(\infty)=B(\infty) = 0
    \, ,
    \label{na:eq:bc-infinity-scalars}
    \\
   &Z(\infty)=1
    \, , &&\qquad    \Phi(\infty)=1
    \, .
    \label{na:eq:bc-infinity-gauge}
\end{alignat}
Since $U$ is determined algebraically  no independent boundary conditions need to be imposed on it, and the boundary conditions given above then lead to $U(0)=B'(0)$  and $U(\infty)=0$.
Altogether, there are ten independent boundary conditions for the five
second-order profiles $f,s,\Phi,B,Z$.

At fixed couplings, the near-origin coefficients
$f_1$, $q$, $\Phi_0$, $z_2$, and $b_1$ in
Eqs.\,\eqref{na:eq:origin-fs}-\eqref{na:eq:origin-BU}
are determined by solving
the field equations subject to regularity at the origin and
the asymptotic boundary conditions.
When $q$ is instead prescribed as a continuation parameter,
one coupling, such as $\beta_S$, is treated as an additional
unknown and determined simultaneously.
Notice that there can be multiple solutions satisfying the same boundary conditions but with different values of, for example, $s(0)=q$. In such cases, throughout the following analysis we consider the solution with the lower tension.

\subsection{Magnetic flux along core-condensed string}
The magnetic flux can be characterized in a gauge-invariant manner
using the 't~Hooft tensor in Eq.\,\eqref{eq:thooft_tensor}. 
For the present ansatz, 
we find 
\begin{align}
\begin{pmatrix}
(D_\rho \widehat\phi\,)^1\\
(D_\rho \widehat\phi\,)^2\\
(D_\rho \widehat\phi\,)^3
\end{pmatrix}
=
2m_ZU(r)
\begin{pmatrix}
\cos\theta \\
-\sin\theta \\
0
\end{pmatrix}
\, , \qquad
\begin{pmatrix}
(D_\theta \widehat\phi\,)^1\\
(D_\theta \widehat\phi\,)^2\\
(D_\theta \widehat\phi\,)^3
\end{pmatrix}
=
-2B(r)
\begin{pmatrix}
\sin\theta\\
\cos\theta\\
0
\end{pmatrix}
\, .
\end{align}
Here, we have used the explicit form of $F^a_{\mu\nu}$ in Appendix~\ref{sec: tension of non ANO}. 
The $(D_\mu \widehat{\phi}\,)^a$ contribution precisely cancels
the non-Abelian commutator term in $F_{\rho\theta}^3$ in Eq.\,\eqref{eq:nonano:CD},
yielding
\begin{align}
    &\mathcal F_{\rho\theta}
    =\frac{2m_Z}{g}(Z'-2BU)+\frac{4m_Z}{g}BU
      =\frac{2m_Z}{g}Z'
    \, ,
    \\
   &\mathcal F_{xy}
      =\frac{\mathcal F_{\rho\theta}}{\rho}
      =\frac{2m_Z^2}{g}\frac{Z'}{r}
   \, .
\label{na:eq:thooft-magnetic-field}
\end{align}

The total magnetic flux of the core-condensed string is therefore
\begin{align}    \Phi_{\mathrm{c.c.}}
    &\equiv\int d^2x\,\mathcal F_{xy}      =\frac{4\pi}{g}\bigl[Z(\infty)-Z(0)\bigr]
      =\frac{4\pi}{g}
    \, ,
    \label{na:eq:quantized-flux}
\end{align}
where we have used $Z(0)=0$ and $Z(\infty)=1$.
Thus the core-condensed  string carries the same quantized 't~Hooft flux
as the unit-winding embedded ANO string, independently of its
core profiles.

\subsection{Benchmark configurations}
\label{na:num:setup}
\begin{figure}[p]
    \centering
    \includegraphics[width=0.98\linewidth]{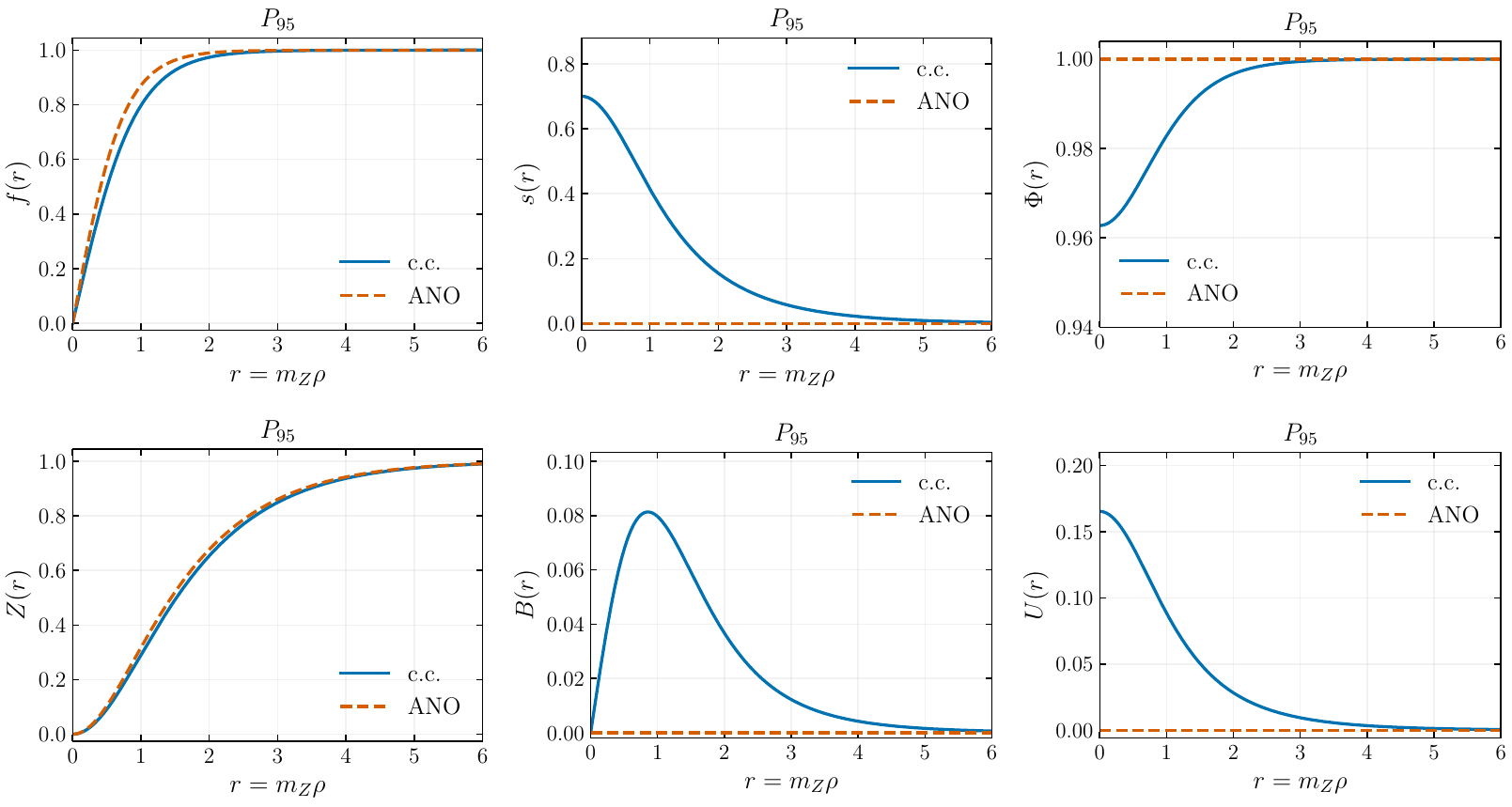}
    \par\vspace{3mm}
    \includegraphics[width=0.98\linewidth]{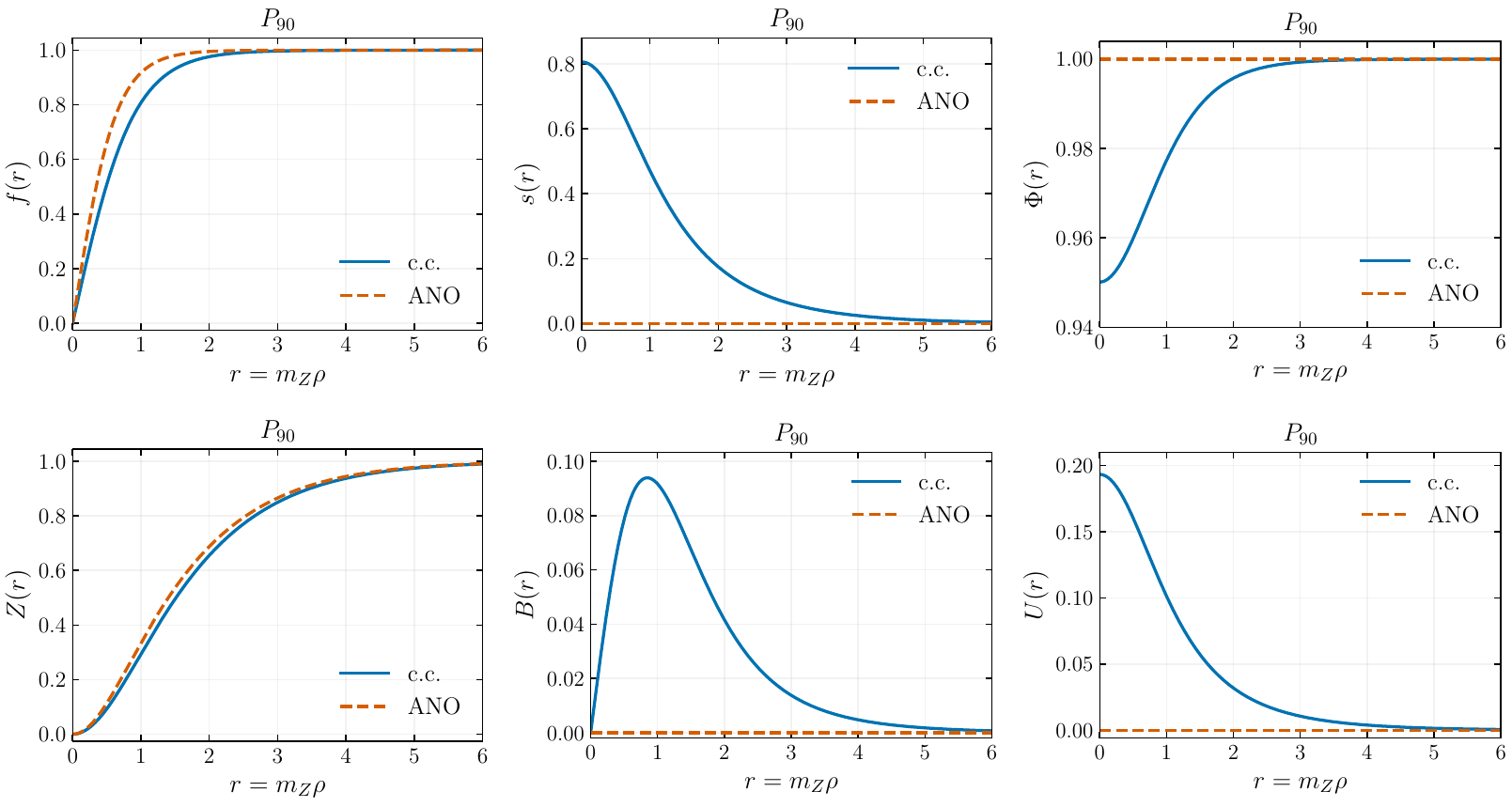}
    \caption{Representative configurations with
    $T_{\text{c.c.}}/T_{\mathrm{ANO}}=0.95$ (upper six panels)
    and $0.90$ (lower six panels), at the parameters in
    Table~\ref{na:tab:target-benchmarks}. In each group, the upper
    row shows $f,s,\Phi$ and the lower row shows $Z,B,U$.
    Solid curves are core-condensed  solutions, and dashed curves are the
    ANO solutions at the same couplings. Both groups use the same
    axis ranges for each profile to facilitate comparison.
    }
    \label{na:fig:target-profiles}
\end{figure}

We present two representative core-condensed  configurations whose tensions
are $95\%$ and $90\%$ of the unstable embedded ANO tension at the same
couplings. 
For the two benchmarks in Table~\ref{na:tab:target-benchmarks}, we consider unit winding and fix
\begin{align}
    \alpha=0.5
    \, , \qquad
    \eta=5
    \, , \qquad
    \beta_M=1
    \, .
    \label{na:num:fixed-parameters}
\end{align}
The two configurations are selected by varying $\beta_S$, where the 
embedded ANO configuration
is classically unstable.
Table~\ref{na:tab:target-benchmarks} lists the two configurations, where the core-condensed  string tensions are
\begin{align}
    \mathcal R_T(P_{95})=T_\text{c.c.}/T_\text{ANO}=0.95
    \, , \qquad
    \mathcal R_T(P_{90})=T_\text{c.c.}/T_\text{ANO}=0.90
    \, ,
    \label{na:num:target-ratios}
\end{align}
respectively.
The six profiles of each are shown in
Fig.\,\ref{na:fig:target-profiles}, together with the ANO profiles at
the same couplings. 
We note that the parameter point $P_{95}$ coincides with the one used in the 2D lattice simulation discussed in Sec.\,\ref{sec:new_strings}. We have also confirmed that the profiles obtained within the present ansatz agree well with those extracted from the lattice simulation.

\begin{table}[t]
    \caption{Two representative core-condensed  configurations whose tensions
are $95\%$ and $90\%$ of the unstable embedded ANO tension at the same
couplings,
    $\alpha=0.5$, $\eta=5$, and $\beta_M=1$.}
    \centering
    \small
    \setlength{\tabcolsep}{5pt}
    \renewcommand{\arraystretch}{1.15}
   \begin{tabular}{cccccc}
    \toprule
    Point & $\beta_S$ & $q$
    & $T_{\mathrm{c.c.}}$ & $T_{\mathrm{ANO}}$
    & $\mathcal R_T$ \\
    \midrule
    $P_{95}$ & 7.92 & 0.700 & 1.47 & 1.55 & 0.95 \\
    $P_{90}$ & 11.8 & 0.806 & 1.52 & 1.68 & 0.90 \\
    \bottomrule
\end{tabular}
    \label{na:tab:target-benchmarks}
\end{table}

The nonwinding doublet component develops a localized condensate,
with a larger core amplitude in $P_{90}$ than in $P_{95}$.
Both configurations also have nonzero charged gauge profiles and
a reduction of the adjoint magnitude in the core.
For larger values of $s(0)$ and smaller values of $\Phi(0)$, the tension of the core-condensed  string becomes lower than that of the corresponding ANO string.

The distinction from the embedded ANO string can be characterized
by the order operator in Eq.\,\eqref{eq:order_parameter}.
For the present ansatz, 
the order operator is given by,
\begin{align}
  \mathcal O(\rho,\theta)
    &=-2v^2V\Phi(r)f(r)s(r)e^{i\theta}
    \, .
    \label{na:num:order-parameter}
\end{align}
Although this quantity vanishes at $r=0$, it is nonzero in the core region where the winding and
nonwinding doublet profiles overlap.
In contrast, $\mathcal O$ vanishes identically on the embedded
ANO configuration, for which $s=0$.
Since the value of
$\mathcal O$ is gauge invariant, the core-condensed  configurations are gauge-inequivalent to the embedded ANO string and represent physically distinct
string solutions.

For the parameter sets in which these core-condensed configurations emerge, the embedded ANO string exhibits a classical instability in the $h_2$ direction. In contrast, as we will show in the next section, no negative fluctuation modes are found around the corresponding core-condensed configurations for the same parameter sets. Thus, these core-condensed  strings are classically stable and have lower tensions than the ANO string. They therefore represent stable solutions connected to the unstable ANO string through its negative fluctuation mode.

\begin{figure}[tbp]
    \centering
\includegraphics[width=0.45\linewidth]{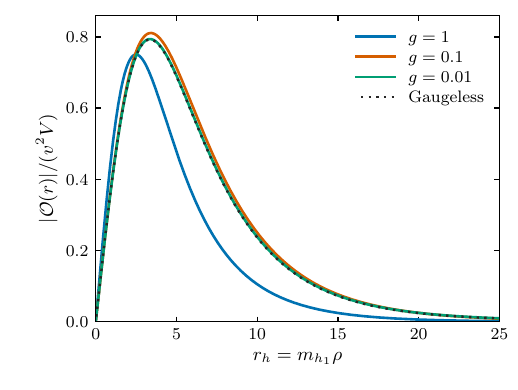}
    \caption{Radial profiles of the gauge-invariant operator
    $|\mathcal{O}(r_h)|/(v^2 V)$ for unit-winding core-condensed  strings
    at $g=1$, $0.1$, and $0.01$, together with the stationary
    solution of the gaugeless scalar theory.
    The radial coordinate is $r_h=m_{h_1}\rho$.
    All curves use $\eta=5$, $\gamma/(8\lambda)=0.01$,
    and $\widetilde{\lambda}/\lambda=1$, as in benchmark~(B)
    of Ref.\,\cite{Blasi:2026iyq}, with $\lambda=1.25$ fixing
    the normalization of the finite-$g$ comparison.}
    \label{fig:nonano-gaugeless-profile}
\end{figure}

The core-condensed  solutions can also be connected to the gaugeless global string configuration
found for benchmark~(B) in Sec.\,7 of Ref.\,\cite{Blasi:2026iyq}.
We take the gaugeless limit 
by sending $g\to0$ at fixed scalar couplings
$\lambda$, $\widetilde{\lambda}$, and $\gamma$ and fixed VEVs $v$ and $V$.
In this limit, the gauge fields decouple and the scalar sector reduces
to the global string model.
The gauge-invariant operator $\mathcal{O}$ provides a direct comparison
between the two descriptions. In Fig.\,\ref{fig:nonano-gaugeless-profile},
we plot its radial magnitude against $r_h=m_{h_1}\rho$, which keeps the
scalar core scale fixed as $g$ is varied.
The convergence of the profile shows that the core structure of the finite-$g$
core-condensed  string approaches that of the global string as $g\to0$.

\section{Classical Stability of the Core-Condensed String}
\label{sec:nonano-negative-modes}

A core-condensed  configuration with a tension below that of the embedded ANO string
need not be a local minimum of the full energy functional. To determine its
classical linear stability, we extend the fluctuation analysis of
Ref.\,\cite{Blasi:2026iyq} to the core-condensed  backgrounds of Sec.\,\ref{sec:profiles}.
The essential difference is that the nonzero backgrounds $\bar h_2$ and
$\bar A_i^{1,2}$, together with the varying adjoint profile, couple the
charged and neutral fluctuations.

\subsection{General fluctuations and the quadratic energy}
\label{subsec:nonano-quadratic-energy}

We denote a static straight background by
$\bar\Psi=(\bar A_i^a,\bar\phi^a,\bar h)$.
Here and below, $i,j=x,y$ denote transverse spatial indices.
We also take
$\bar A_t^a=\bar A_z^a=0$. The background is required to satisfy the profile equations and boundary conditions in Sec.\,\ref{na:subsec:boundary}. 
We introduce the fluctuation fields,
\begin{align}
 A_i^a=\bar A_i^a+\epsilon a_i^a\, ,\qquad \phi^a=\bar\phi^a+\epsilon\xi^a\, ,\qquad
 h&=\bar h+\epsilon\psi\, ,
 \label{eq:na-stab-fluctuations}
\end{align}
where $a_i^a$ and $\xi^a$ are real, whereas $\psi$ is a complex doublet.
The transverse fluctuation vector $u=(a_i^a,\xi^a,\psi)$ thus contains
thirteen real components.
The gauge choice $\bar\phi^{1,2}=0$, 
used to display the background does
not imply $\xi^{1,2}=0$ in this fluctuation problem.
The charged adjoint components are defined by
$a_i^\pm = (a_i^1\mp i a_i^2)/\sqrt{2}$ and 
$\xi^\pm=(\xi^1\mp i\xi^2)/\sqrt2$,
respectively.

We use physical Cartesian coordinates  $(t,x,y,z)$ in the following expressions
and
write $T^a=\sigma^a/2$. 
The background covariant derivatives are
\begin{align}
 \bar D_i\psi=\partial_i\psi-ig\bar A_i^aT^a\psi\, ,\qquad
 \bar D_i X=\partial_i X+g\bar A_i\times X\, ,
 \label{eq:na-stab-background-derivatives}
\end{align}
for a doublet and an adjoint vector, respectively. 
The external product of the 
triplets denote 
$(A\times B)^a = \epsilon^{abc}A^bB^c$.
Now, let us introduce 
the linear variations
\begin{align}
  &f_{ij}=\bar D_i a_j-\bar D_j a_i\, ,
 \notag\\
 &c_i=\bar D_i\xi+g a_i\times\bar\phi\, ,
 \notag\\
 & d_i=\bar D_i\psi-ig a_i^aT^a\bar h\, .
 \label{eq:na-stab-linear-variations}
\end{align}
These linear variations transform covariantly under the gauge transformation in which the background gauge field transforms inhomogeneously.

Since the first variation vanishes on a stationary background, the tension
has the expansion
\begin{align}
 \mu[\bar\Psi+\epsilon u]
 &=\bar\mu+\epsilon^2\mathcal Q[u]+O(\epsilon^3)\, ,
 \label{eq:na-stab-energy-expansion}
\end{align}
where
\begin{align}
 \mathcal Q[u]=\int d^2x\,\biggl\{&
 \frac14 f_{ij}\cdot f_{ij}
 +\frac g2\bar F_{ij}\cdot(a_i\times a_j)
 +\frac12 c_i\cdot c_i
 +g(\bar D_i\bar\phi)\cdot(a_i\times\xi)
 + d_i^\dagger d_i
 \notag\\
 &+2\operatorname{Re}\!\left[
 (\bar D_i\bar h)^\dagger(-ig a_i^aT^a\psi)\right]
 +\mathcal V^{(2)}\biggr\}\, .
 \label{eq:na-stab-full-quadratic-form}
\end{align}
Both orders of $i,j=x,y$ are included in the repeated-index sum. 
Notice that there are kinetic mixing terms between $a_i$ and scalar fields.
The quadratic potential of the fluctuations is given by
\begin{align}
 \mathcal V^{(2)}={}&
 \lambda\left[ \bigl(2\operatorname{Re}\bar h^\dagger\psi\bigr)^2
+2\qty(\bar h^\dagger\bar h-v^2)\psi^\dagger\psi\right]
+\widetilde\lambda\left[
4(\bar\phi\cdot\xi)^2+2\qty(\bar{\phi}\cdot\bar{\phi}-V^2)\xi\cdot\xi\right]
 \notag\\
 &+\frac\gamma4\left\{
 \left|\qty(\bar\phi^a\sigma^a-V\mathbf1_2)\psi+(\xi^a\sigma^a)\bar h\right|^2
 +2\operatorname{Re}\!\left[
\qty(\qty(\bar\phi^a\sigma^a-V\mathbf1_2)\bar{h})^\dagger(\xi^a\sigma^a)\psi\right]\right\}\, .
 \label{eq:na-stab-quadratic-potential}
\end{align}

We define the inner product on fluctuations by
\begin{align}
\langle u_1,u_2\rangle
&=\int d^2x\left[
a_{1i}\cdot a_{2i}+\xi_1\cdot\xi_2
+2\operatorname{Re}(\psi_1^\dagger\psi_2)\right]\, .
\end{align}
The factor of two in the doublet contribution follows from the normalization of its complex kinetic term. With this inner product, the Hessian $\mathcal H$ determines the quadratic form $\mathcal Q[u]$ through
\begin{align}
\mathcal Q[u]&=\frac12\langle u,\mathcal H u\rangle\, .
\label{eq:na-stab-kinetic-norm}
\end{align}
We then examine whether the Hessian admits negative eigenvalues to assess the classical instability.

Identifying negative modes requires careful treatment of gauge fixing and its contribution to the fluctuation operator. 
We discuss these issues in Appendix~\ref{app:stability}, along with the $z$-dependence of the fluctuations, fluctuations of the longitudinal gauge-field components, and the treatment of the three zero modes associated with the string moduli.
\subsection{Numerical stability analysis}
\label{subsec:nonano-numerical-analysis}

We analyze the classical stability using the thirteen-component fluctuation
operator derived in Appendix~\ref{app:na-m-sector-equations}.
The background is invariant under a combined spatial rotation,
constant gauge transformation, and global $\mathrm{U}(1)_h$ transformation.
Thus, the Hessian is block diagonal in the angular-momentum basis, with each block acting on fluctuation modes of fixed ``angular momentum".
We label the angular-sector by $m$ (see Appendix~\ref{subsec:nonano-angular-sectors}).

In each angular sector $m$, 
we solve the eigen-equation of the Hessian,
\begin{align}
    \widehat{\mathcal H}_m u_m(r)
    =
    \hat\Lambda\,u_m(r)
    \, ,
    \label{eq:na-num-eigenvalue}
\end{align}
where $r = m_Z\rho$. 
Here, $\widehat{\mathcal H}_m$ and 
$\hat{\Lambda}$ denotes
the dimensionless Hessian 
and its eigenvalue of the $m$-sector.
For a detailed account of the numerical procedure, see Appendices~\ref{subsec:nonano-angular-sectors} through~\ref{app:na-numerical-procedure}.

\begin{figure}[t]
    \centering
\includegraphics[width=0.49\linewidth]        {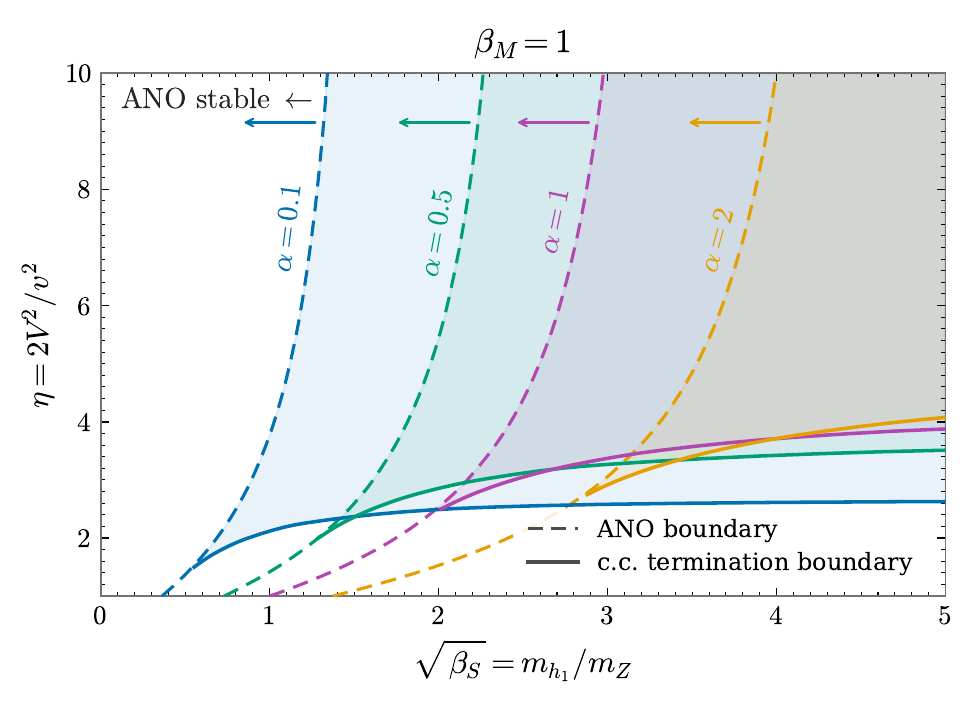}
    \hfill
\includegraphics[width=0.49\linewidth]
{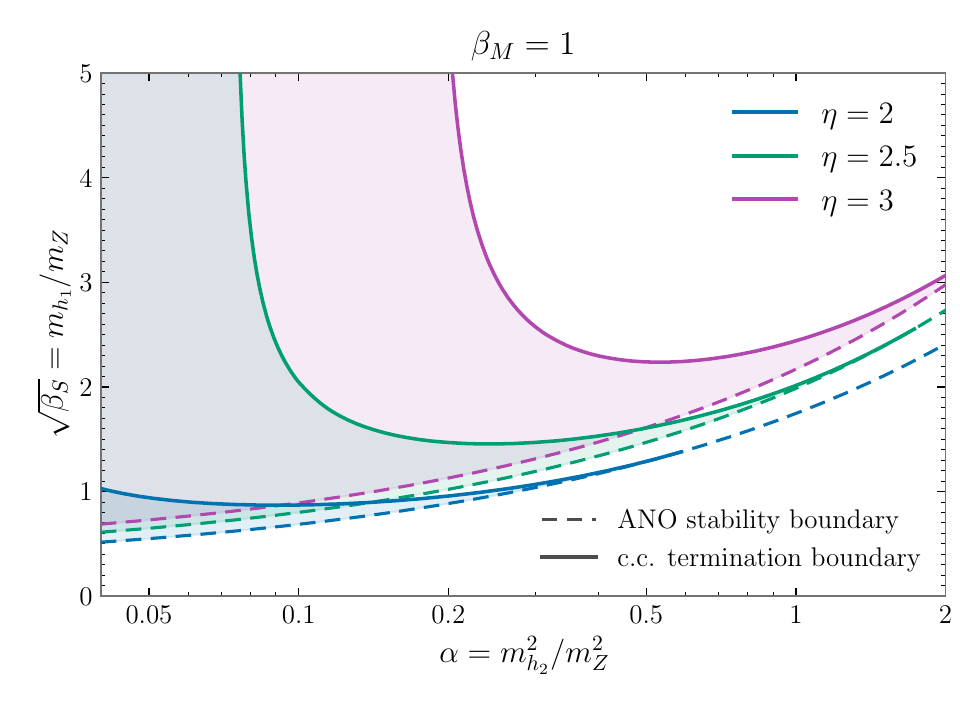}
    \caption{
        The regions of the stable core-condensed  string for  $\beta_M=1$ (shaded regions).
        Left: the $(\sqrt{\beta_S},\eta)$ plane for
        $\alpha=0.1$, $0.5$, $1$, and $2$.
        Right: the $(\alpha,\sqrt{\beta_S})$ plane for
        $\eta=2$, $2.5$, and $3$, with a logarithmic horizontal axis.
        Dashed and solid curves denote the ANO boundary and the
        core-condensed  termination point, respectively. 
        The arrows indicate the embedded ANO-classically stable
        side.
    }
    \label{fig:nonano-stability-boundaries}
\end{figure}

Figure~\ref{fig:nonano-stability-boundaries} summarizes the resulting
boundaries of the 
core-condensed string solution
for $\beta_M=1$.
We evaluate the full fluctuation spectra in the sectors $m=0,1,2$. 
By the $m\leftrightarrow -m$ symmetry, this covers all angular sectors with $|m|\leq2$ for each parameter point.
As shown in Appendix~\ref{app: higher momentum},
for the unit-winding string configuration, 
the centrifugal terms restrict the search for negative modes to the sectors with $|m|\le2$
(see also Ref.\,\cite{Blasi:2026iyq} for the embedded ANO configuration). 

The left and right panels show the regions in which classically stable core-condensed string solutions exist in the $(\sqrt{\beta_S},\eta)$ and $(\alpha,\sqrt{\beta_S})$ planes, respectively. In each panel, the embedded ANO string is classically stable on the smaller-$\sqrt{\beta_S}$ side of the dashed curves. The locations of these dashed curves are consistent with the stability boundary obtained in Ref.\,\cite{Blasi:2026iyq}. On the larger-$\sqrt{\beta_S}$ side of the solid curves, no classical core-condensed string solution corresponding to the ansatz considered here is found. Thus, the shaded regions bounded by the dashed and solid curves indicate the parameter ranges in which classically stable core-condensed string solutions exist. Neither panel contains a parameter region in which the embedded ANO string and a core-condensed string are both classically stable.

\begin{figure}[t]
    \centering
    \begin{minipage}[t]{0.49\textwidth}
        \centering
        \includegraphics[width=\textwidth]{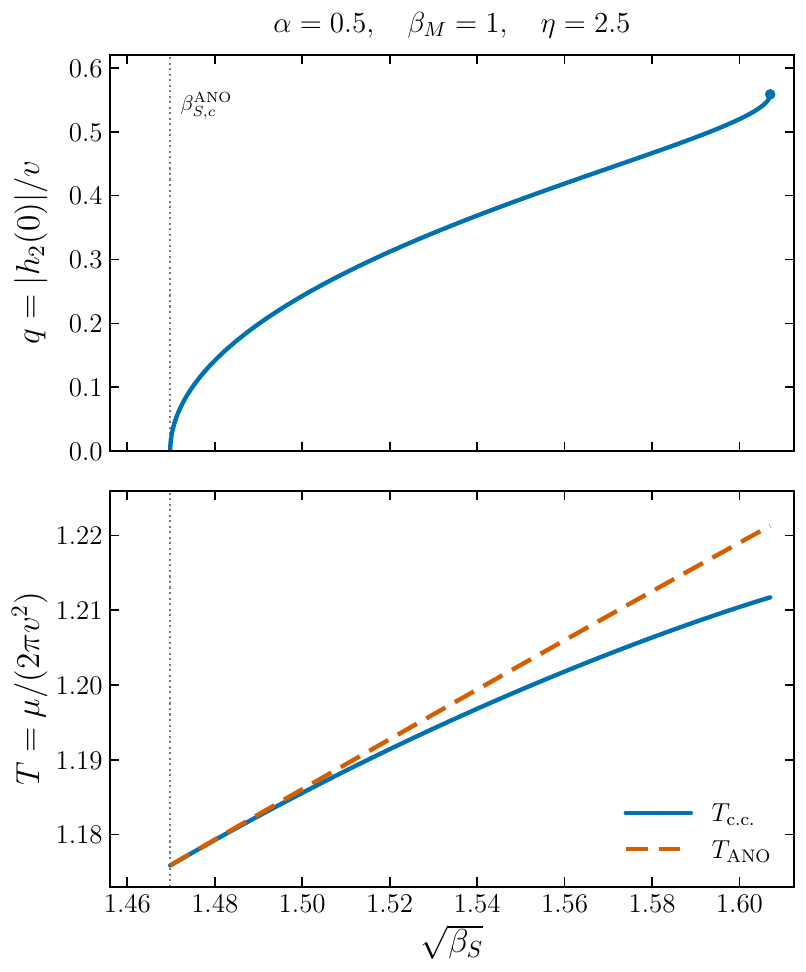}
    \end{minipage}
    \hfill
    \begin{minipage}[t]{0.49\textwidth}
        \centering
        \includegraphics[width=\textwidth]{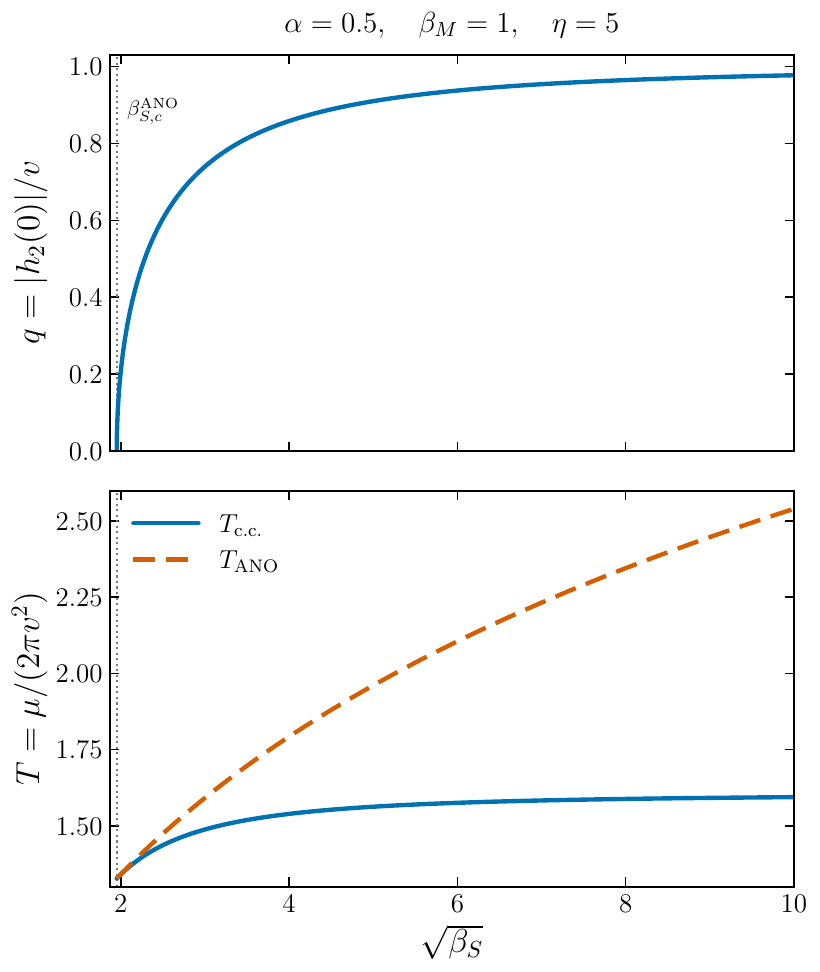}
    \end{minipage}
    \caption{
    Core-condensed string branches for
    $\alpha=0.5$ and $\beta_M=1$,
    with $\eta=2.5$ (left) and $\eta=5$ (right).
    In the upper panels, the core condensate
    $q=|h_2(0)|/v$ is shown as a function of $\beta_S$.
    The vertical dotted line indicates the stability boundary
    $\beta_{S,c}^{\mathrm{ANO}}$ of the embedded ANO string.
    In the lower panels, the tensions of the dimensionless core-condensed  and embedded ANO
    strings at the same couplings are shown by the solid blue and
    dashed orange curves, respectively.
    For $\eta=2.5$, the stable core-condensed  branch terminates at a fold at
    finite $\beta_S$, where $d\beta_S/dq=0$.     For $\eta=5$, no termination point is found, and the branch
    continuously extends to large $\beta_S$.
    }
    \label{fig:nonano-branches-tension}
\end{figure}

Figure~\ref{fig:nonano-branches-tension} shows the classically stable core-condensed  branches as $\beta_S$ is varied for $\eta=2.5$ (left) and $\eta=5$ (right), with the remaining parameters fixed at $\alpha=0.5$ and $\beta_M=1$.%
\footnote{In our actual analysis, we vary the core condensate $q=s(0)$ while simultaneously solving for the value of the coupling $\beta_S$, which provides the series of solutions with  $\beta_S(q)$.}
The core-condensed  branch emerges continuously from the embedded ANO solution at $\beta_{S,c}^{\mathrm{ANO}}$, where the nonwinding condensate vanishes, $q\to0$,
and $T_\mathrm{c.c.}=T_\mathrm{ANO}$.
The value of $\beta_{S,c}^{\mathrm{ANO}}$ corresponds to the dashed boundary shown in Fig.\,\ref{fig:nonano-stability-boundaries}.
Beyond this point, the second doublet scalar component develops a nonzero condensate $q\neq 0$ in the string core.

For $\eta=2.5$, the condensate grows along the branch until the solution reaches a termination point at a finite value of $\beta_S$.
At the termination point, $d\beta_S/dq=0$ with $d^2\beta_S/dq^2<0$.
By contrast, for $\eta=5$, the condensate
$q$ approaches unity as $\beta_S$ is increased, and no analogous termination point is encountered.
The behavior of these solutions will be discussed in the next subsection~\ref{na:subsec:large-beta}.

The lower panels compare the corresponding string tensions.
Near $\beta_{S,c}^{\mathrm{ANO}}$, 
the core-condensed and embedded ANO branches merge, and their tensions coincide.
Away from the ANO stability boundary, the core-condensed string has a lower tension than the embedded ANO string.
For $\eta=2.5$, the tension difference remains relatively modest before the stable branch
of the core-condensed string reaches the termination point.
For $\eta=5$, however, the separation becomes increasingly pronounced as $\beta_S$ increases.  The core-condensed tension varies only slowly, whereas the embedded ANO tension continues to grow logarithmically.
Thus, the development of the core condensate provides an energetically favorable deformation of the embedded ANO string over an extended region of parameter space.

\subsection{Large--\texorpdfstring{$\boldsymbol{\beta_S}$}{betaS} behavior}
\label{na:subsec:large-beta}

The behavior of the core-condensed  branch at large $\beta_S$ can be understood
from the competition between filling the string core with the
nonwinding doublet component and the energy cost of this condensate.
Whether the resulting branch persists to arbitrarily large $\beta_S$
also depends on the response of the adjoint scalar and the gauge fields.
The normalized scalar potential  in Eq.\,\eqref{eq:nonano:W} can be rewritten as,
\begin{align}
    \mathcal W(f,s,\Phi)=
\frac{\beta_S}{4}(f^2+s^2-1)^2
+\frac{\beta_M\eta^2}{16}(\Phi^2-1)^2+\frac{\alpha}{4}
\left[(\Phi-1)^2f^2+(\Phi+1)^2s^2\right]\, .
\label{na:eq:large-beta-potential}
\end{align}

\subsubsection*{Formation of the core condensate}
For the embedded ANO string, the winding component $f$ vanishes at the
origin, while $s=0$ entirely.
The doublet norm is therefore suppressed in the string core region.
When the adjoint remains near its vacuum value, $\Phi\simeq1$, the local
potential in a region where $f\simeq0$ is approximately 
\begin{align}
    \mathcal W_{\mathrm{core}}(0,s,1)
    &\sim
    \frac{\beta_S}{4}(s^2-1)^2+\alpha s^2
    \, .
    \label{na:eq:large-beta-pinned-core}
\end{align}
Relative to the unfilled core, a nonzero $s$ changes this potential by
\begin{align}
    \Delta\mathcal{W}_{\mathrm{core}}
    = \mathcal{W}_{\mathrm{core}}(0,s,1)- \mathcal{W}_{\mathrm{core}}(0,0,1)\sim
    \left(\alpha-\frac{\beta_S}{2}\right)s^2
    +\frac{\beta_S}{4}s^4
    \, .
    \label{na:eq:large-beta-core-gain}
\end{align}
Thus increasing $\beta_S$ favors 
developing a nonwinding condensate, 
whereas the portal interaction
opposes this deformation through the mass term $\alpha s^2$.
This local competition explains the tendency toward core condensate.
The actual ANO boundary at $\beta_{S,c}^{\mathrm{ANO}}$ is determined by the
full fluctuation operator, 
including radial gradients and gauge-field
mixing. Thus, the ANO boundary in Fig.\,\ref{fig:nonano-stability-boundaries}
deviates from the local estimate, $\beta_S=2\alpha$.
\subsubsection*{The limiting tension and its approach}
At fixed $\alpha$ and $\beta_M>0$, large $\eta$ makes the charged gauge bosons and the adjoint scalar heavy relative to $m_Z$, while $m_{h_2}/m_Z$ remains fixed. In this regime, we expect a smooth $\beta_S\to\infty$ limit for the core-condensed branch. The condensate $s(0)=q$ allows the doublet to retain a nonzero norm at the origin, where  $f(0)=0$. We also expect that the branch admits a regular expansion in $1/\beta_S$ about this limit.

As $\beta_S\to\infty$, the quartic doublet potential enforces $f^2+s^2=1$, so the doublet profiles can be parametrized by a single function $\zeta(r)$,
\begin{align}
    f(r)&=\sin\zeta(r)\, , \qquad
    s(r)=\cos\zeta(r)\, .
    \label{na:eq:large-beta-angle}
\end{align}
The quartic term vanishes on this constraint surface, leaving a tension functional independent of $\beta_S$.
The appendix~\ref{app:limiting tension} gives the constrained energy density in Eq.\,\eqref{na:eq:large-beta-energy} and the resulting expansion is 
\begin{align}
    T_{\mathrm{c.c.}}
&=T_{\mathrm{c.c.}}\big|_{\beta_S=\infty}
    -\frac{\mathcal K\big|_{\beta_S=\infty}}{\beta_S}
    +O(\beta_S^{-2})\, ,
    \label{eq:constrained tension}
\end{align}
with the expansion coefficient $\mathcal K\big|_{\beta_S=\infty}$ in Eq.\,\eqref{na:eq:large-beta-tension-expansion}. 
Since $\mathcal K\big|_{\beta_S=\infty}>0$, the tension approaches its limiting value from below.

For $\alpha=0.5$, $\beta_M=1$, and $\eta=5$, solving the constrained equations gives
\begin{align}
    T_{\mathrm{c.c.}}\big|_{\beta_S=\infty}&\simeq 1.60\, , \qquad
    \mathcal K\big|_{\beta_S=\infty}\simeq 1.05\, .
\end{align}
The $\eta=5$ curve in Fig.\,\ref{fig:nonano-branches-tension} illustrates the approach from below. The limiting tension agrees with an independent extrapolation of the full numerical solutions to $\beta_S=\infty$.

\subsubsection*{The termination point and its dependence on $\eta$}
\begin{table}[t]
  \centering
  \caption{Large-$\beta_S$ asymptotic parameters $\eta_c(\infty)$ and $D$ for the
termination point of the core-condensed branch at $\beta_M=1$, as defined
in Eq.~\eqref{na:eq:fold-large-beta-boundary}.}
  \label{tab:cc-termination-point-asymptotics}
  \begin{tabular}{ccc}
    \hline
    $\alpha$ & $\eta_c(\infty)$ & $D$ \\
    \hline
    0.1 & 2.66 &  0.691 \\
    0.5 & 3.65 &  3.65 \\
    1   & 4.18 &  7.77 \\
    2   & 4.74 & 16.8  \\
    \hline
  \end{tabular}
\end{table}
As $\eta=m_W^2/m_Z^2$ decreases, the mass hierarchy between the charged gauge bosons and the $Z$ boson narrows, and the underlying $\mathrm{SU}(2)$ dynamics become increasingly important in the string core. This gives a qualitative picture of why the core-condensed branch can terminate as $\eta$ is lowered. At fixed $\alpha$ and $\beta_M$, the numerical termination boundary in the left panel of Fig.\,\ref{fig:nonano-stability-boundaries} approaches the threshold value $\eta_c(\infty)$ from below, 
\begin{align}
    \eta_c(\beta_S)
    &=\eta_c(\infty)
      -\frac{D}{\beta_S}
      +O(\beta_S^{-2})\, ,
    \qquad D>0\, .
    \label{na:eq:fold-large-beta-boundary}
\end{align}
Table~\ref{tab:cc-termination-point-asymptotics} lists the numerical values
of $\eta_c(\infty)$ and $D$ for the four values of $\alpha$ shown in
Fig.\,\ref{fig:nonano-stability-boundaries}.

\section{Conclusions and Discussion}
\label{sec:conclusions}

In this paper, we have investigated string configurations beyond
the embedded ANO solution in an
$\mathrm{SU}(2)$ gauge theory with a real adjoint scalar and
a complex fundamental scalar.
Although the embedded ANO string is an exact solution of the
classical field equations, it develops negative fluctuation modes
in certain regions of parameter space~\cite{Chitose:2023dam,Blasi:2026iyq}.
We have shown that this classical instability does not necessarily
lead to the disappearance of the string.
Instead, the unstable ANO configuration can be connected to
a distinct core-condensed string solution with lower tension and a different
realization of the global $\mathrm{U}(1)_h$ symmetry.

We first searched for core-condensed  string configurations by minimizing
the classical energy on a two-dimensional lattice without imposing
rotational symmetry.
Motivated by the resulting configurations, we then constructed core-condensed  string solutions characterized by a
condensate of the nonwinding component of the doublet scalar
in the string core.
The condensate is accompanied by nonvanishing charged gauge-field
profiles and a deformation of the adjoint scalar.
These configurations are physically distinct from the embedded
ANO string, as demonstrated by the nonvanishing gauge-invariant order-operator $\mathcal{O}$.
Notice that although we restricted ourselves to the specific potential~\eqref{eq:potential} in this paper, we checked that adding a potential term $\lambda'(h^\dagger h-v^2)(\phi^2-V^2)$ with small $\lambda'$ does not alter the picture qualitatively.

To examine the classical stability of these configurations,
we derived the full quadratic fluctuation operator, including
coupled scalar and gauge-field fluctuations.
Our numerical analysis demonstrated the existence of a region
of parameter space in which the core-condensed configurations
have no negative fluctuation modes.

The classical stability of the core-condensed strings does
not imply absolute stability.
Since the vacuum manifold of the fully broken
$\mathrm{SU}(2)$ gauge theory has a trivial fundamental group,
these strings are not topologically protected and can decay
through the quantum nucleation of monopole--antimonopole
pairs.
Their modified core structure and reduced tension may alter
the quantum breaking rate relative to estimates based on
the embedded ANO configuration.
Determining this rate requires a dedicated analysis of
quantum tunneling in the core-condensed string background
and remains a task for future work.

The core-condensed strings also motivate a reassessment of the
cosmological implications of this model in regions where
the embedded ANO string is classically unstable.
In particular, if their quantum breaking rate is higher/lower 
than the corresponding estimates for the embedded ANO
configuration, the resulting change in the network lifetime
could shift the region of model parameters favored by a
metastable-string interpretation of the PTA signal.

Another direction for future work is the classical
evolution of the core-condensed strings, including
monopole--antimonopole dynamics associated with string
reconnection.
If the core condensate substantially alters the reconnection
dynamics, it will also be important to determine whether
the network reaches a scaling regime and how its scaling
properties are affected.
Time-dependent simulations would clarify these processes
and their implications for the evolution and survival
of the string network.

Finally, the spontaneous breaking of the global
$\mathrm{U}(1)_h$ symmetry in the string core gives
rise to a phase degree of freedom localized on
the string worldsheet.
In analogy with Witten's superconducting
strings~\cite{Witten:1984eb}, the core-condensed
strings may exhibit superfluid-like behavior,
supporting currents associated with the global
$\mathrm{U}(1)_h$ symmetry.
The dynamics of such currents and their possible
cosmological implications deserve further investigation.

\section*{Acknowledgements}
This work is
supported by Grant-in-Aid for Scientific Research from the Ministry of Education, Culture, Sports,
Science, and Technology (MEXT), Japan, 22K03615, 24K23938, 25H00644, 26K07102 (M.I.), 26K00719, 26K22326 (S.S.) and by World
Premier International Research Center Initiative (WPI), MEXT, Japan. This work is also supported
by Grant-in-Aid for JSPS Research Fellow 24KJ0832 and by FoPM, WINGS Program, the University
of Tokyo (A.C.).
The authors acknowledge OpenAI for providing access to ChatGPT for Academic Researchers.


\appendix
\section{Global symmetries and the general scalar potential}
\label{app:symmetry}

In this appendix, we discuss the global symmetries of the scalar
potential in Eq.\,\eqref{eq:potential} and clarify its relation
to the most general renormalizable scalar potential.

\subsection{Custodial symmetry}

The fundamental representation of $\mathrm{SU}(2)$ is pseudoreal.
Consequently, the conjugate doublet
\begin{align}
 \widetilde h=i\sigma^2h^*
\end{align}
transforms in the same way as $h$ under
$\mathrm{SU}(2)_{\mathrm{gauge}}$.
Introducing the matrix
\begin{align}
 \mathcal H=(\widetilde h,h)\, ,
\end{align}
we can write the doublet kinetic term as
\begin{align}
 (D_\mu h)^\dagger D^\mu h
 =
 \frac12\operatorname{Tr}\left[
 (D_\mu\mathcal H)^\dagger(D^\mu\mathcal H)
 \right]\, .
\end{align}
This expression is invariant under
\begin{align}
 \mathcal H\to G(x)\mathcal H R^\dagger\, ,
 \qquad
 G(x)\in\mathrm{SU}(2)_{\mathrm{gauge}}\, ,
 \qquad
 R\in\mathrm{SU}(2)_R\, ,
\end{align}
where the global right action defines the custodial
$\mathrm{SU}(2)_R$ symmetry.

To characterize the custodial transformation properties of
the scalar interactions, let us introduce the gauge-invariant
operators
\begin{align}
 X=h^\dagger\Phi_A h\, ,
 \qquad
 \mathcal O=h^Ti\sigma^2\Phi_A h\, ,
 \qquad
 \Phi_A=\phi^a\sigma^a\, .
\end{align}
These operators satisfy
\begin{align}
 \mathcal H^\dagger\Phi_A\mathcal H
 =
 \begin{pmatrix}
 -X & -\mathcal O\\
 -\mathcal O^* & X
 \end{pmatrix}\, .
\end{align}
Under the custodial symmetry, this matrix transforms as
\begin{align}
 \mathcal H^\dagger\Phi_A\mathcal H
 \to
 R\bigl(\mathcal H^\dagger\Phi_A\mathcal H\bigr)R^\dagger\, .
\end{align}
Thus, $X$, $\mathrm{Re}\,\mathcal O$, and
$\mathrm{Im}\,\mathcal O$ form a custodial triplet.

The portal interaction in Eq.\,\eqref{eq:potential}
can be written as
\begin{align}
 V_{\mathrm{portal}}
 =
 \frac{\gamma}{4}(\phi^2+V^2)h^\dagger h
 -\frac{\gamma V}{2}X\, ,
\end{align}
where $\phi^2=\phi^a\phi^a$.
The first term is a custodial singlet, whereas the second
selects a direction in the custodial triplet and explicitly
breaks $\mathrm{SU}(2)_R$ to $\mathrm{U}(1)_R$.
This subgroup is the global phase symmetry
$\mathrm{U}(1)_h$ in Eq.\,\eqref{eq:global_u1}.

The model is also invariant under the generalized charge
conjugation
\begin{align}
 h\to i\sigma^2h^*\, ,
 \qquad
 \phi^a\to-\phi^a\, ,
 \qquad
 A_\mu^a\to A_\mu^a\, .
\end{align}
This transformation acts on the scalar operators as
\begin{align}
 X\to X\, ,
 \qquad
 \mathcal O\to\mathcal O^*\, .
\end{align}
Applying it twice gives $h\to-h$, which is equivalent to
the action of the center of $\mathrm{SU}(2)_{\mathrm{gauge}}$.
It therefore acts as an order-two reflection on
gauge-invariant operators.
Together with the continuous phase rotations, this
reflection generates a global $\mathrm{O}(2)$ symmetry
acting on gauge-invariant operators.

For the aligned vacuum
\begin{align}
 \langle h\rangle=
 \begin{pmatrix}v\\0\end{pmatrix}\, ,
 \qquad
 \langle\phi^a\rangle=V\delta^{a3}\, ,
 \qquad
 v,V>0\, ,
\end{align}
the global transformation $h\to e^{i\omega}h$ can be
compensated by the gauge transformation
$G=\exp(-i\omega\sigma^3)$, which leaves the adjoint
expectation value unchanged.
Hence the global $\mathrm{U}(1)_h$ symmetry is not
spontaneously broken in the bulk vacuum.

\subsection{General renormalizable potential}

Up to an additive constant and a custodial
$\mathrm{SU}(2)_R$ field redefinition, the most general
renormalizable scalar potential for $h$ and $\phi^a$
can be written as
\begin{align}
 V_{\mathrm{gen}}={}&
 \lambda(h^\dagger h)^2
 +\widetilde\lambda(\phi^2)^2
 +\hat\lambda\,\phi^2h^\dagger h
 -m_h^2h^\dagger h
 -m_\phi^2\phi^2
 -c\,\phi^a h^\dagger\sigma^a h\, .
 \label{eq:general_potential}
\end{align}
All coefficients are real, and $c$ can be taken to be
nonnegative by the field redefinition $\phi^a\to-\phi^a$.

To see why this form is general, consider an additional
cubic interaction
\begin{align}
 \,h^Ti\sigma^2\Phi_A h+\mathrm{h.c.}
 =
 \,\mathcal O+\mathrm{h.c.}\, .
 \label{eq: operator O}
\end{align}
Since $X$, $\mathrm{Re}\,\mathcal O$, and
$\mathrm{Im}\,\mathcal O$ form a custodial triplet,
the full cubic interaction can be aligned with the
$X$ direction by an $\mathrm{SU}(2)_R$ field redefinition,
with its overall coefficient absorbed into $c$.
The potential therefore still preserves a continuous
global $\mathrm{U}(1)$ symmetry, which acts as a phase
rotation of the redefined doublet.
Its generator is generally rotated relative to that
of $\mathrm{U}(1)_h$ in the original field basis.
Thus, the additional interaction
in Eq.\,\eqref{eq: operator O} can be omitted
without loss of generality.

For the aligned vacuum specified above, the stationarity
conditions give
\begin{align}
 m_h^2
 &=
 2\lambda v^2+\hat\lambda V^2-cV\, ,
 \\
 m_\phi^2
 &=
 2\widetilde\lambda V^2+\hat\lambda v^2
 -\frac{cv^2}{2V}\, .
\end{align}
Using these relations and $\Phi_A^2=\phi^2\mathbf 1_2$,
we can rewrite Eq.\,\eqref{eq:general_potential} as
\begin{align}
 V_{\mathrm{gen}}={}&
 \lambda(h^\dagger h-v^2)^2
 +\widetilde\lambda(\phi^2-V^2)^2
 +\frac{c}{2V}\bigl|(\Phi_A-V\mathbf 1_2)h\bigr|^2
+\lambda'
 (h^\dagger h-v^2)(\phi^2-V^2)\, ,
\label{eq:general_shifted}
\end{align}
up to an irrelevant constant, where
\begin{align}
 \lambda'=\hat\lambda-\frac{c}{2V}\, .
\end{align}

Comparing Eq.\,\eqref{eq:general_shifted} with
Eq.\,\eqref{eq:potential}, we find that the potential
used in the main text corresponds to
\begin{align}
 c=\frac{\gamma V}{2}\, ,
 \qquad
 \lambda'=0\, .
\end{align}
The additional mixed quartic term proportional to
$\lambda'$ preserves the same global
$\mathrm{O}(2)$ symmetry.

The physical role of $\lambda'$ is apparent from
the mass matrix of the radial scalar fluctuations.
Writing the canonically normalized fluctuations as
\begin{align}
 h_1=v+\frac{H}{\sqrt2}+\cdots\, ,
 \qquad
 \phi^3=V+\varphi\, ,
\end{align}
we obtain the off-diagonal mass-squared entry
\begin{align}
 (M^2)_{H\varphi}
 =
 2\sqrt2\,\lambda' vV\,\, .
\end{align}
Thus, the potential used in the main text has no
tree-level mixing between the two radial scalar modes.
The choice $\lambda'=0$ is a simplifying assumption
that is not required by the global symmetry.
Notice that adding a potential term $\lambda'(h^\dagger h-v^2)(\phi^2-V^2)$ 
with small $\lambda'$ does not alter the qualitative behavior
of the string solutions.

\section{Analysis of the Non-ANO String Tension}
\label{sec: tension of non ANO}
In this appendix, we present the string tension and the equations of motion for the profile functions associated with the ansatz introduced in Sec.\,\ref{sec:profiles}. Throughout this appendix, a prime denotes differentiation with respect to the dimensionless radial coordinate 
$r =m_Z\rho$, i.e., $d/dr$.
\subsection{Gauge-field strength and its energy contribution}
\label{eq:nonano:gauge}

By substituting the ansatz in Eq.\,\eqref{na:eq:gauge-ansatz} into
\begin{align}
    F_{\mu\nu}^a
    &=\partial_\mu A_\nu^a-\partial_\nu A_\mu^a
      +g\epsilon^{abc}A_\mu^bA_\nu^c
    \, ,
    \label{eq:nonano:F-definition}
\end{align}
the only nonzero independent components are
given by,
\begin{alignat}{2}
    &\begin{pmatrix}
        F_{\rho\theta}^1\\[3pt]
        F_{\rho\theta}^2\\[3pt]
        F_{\rho\theta}^3
    \end{pmatrix}
    =\frac{2m_Z}{g}
      \begin{pmatrix}   C\cos\theta\\[3pt]
          -C\sin\theta\\[3pt]
          D
      \end{pmatrix}
    \, ,
    \label{eq:nonano:F-components}
    \\[4pt]
   & C=B'+(2Z-1)U
    \, , &&\qquad
    D=Z'-2BU
    \, .
    \label{eq:nonano:CD}
\end{alignat}
The term $-U$ in $C$ originates from
$-\partial_\theta A_\rho^a$, while $2ZU$ and $-2BU$ arise from
the non-Abelian commutator term. $F_{\rho\theta}^3$ is not
simply the curl of the neutral gauge field when $B$ and $U$ are
nonzero. 
Note that the Cartesian magnetic field is
\begin{align}    F_{xy}^a&=\frac{F_{\rho\theta}^a}{\rho}
    \, .
    \label{eq:nonano:F-cartesian}
\end{align}

The gauge contribution to the static energy density is
\begin{align}
    \varepsilon_A
    &=\frac14 F_{ij}^aF_{ij}^a
      =\frac12 F_{xy}^aF_{xy}^a
=v^2m_Z^2\frac{C^2+D^2}{r^2}
    \, ,
    \label{eq:nonano:gauge-energy}
\end{align}
where $i,j=x,y$ in the first expression are summed over both
orders. The factor $1/2$ multiplying $F_{xy}^aF_{xy}^a$ follows
from the normalization $-F_{\mu\nu}^aF^{a\mu\nu}/4$ of the
Yang--Mills Lagrangian.

\subsection{Covariant derivative of the adjoint scalar}
\label{eq:nonano:adjoint}

Using
\begin{align}
    (D_\mu\phi)^a
    &=\partial_\mu\phi^a+g\epsilon^{abc}A_\mu^b\phi^c
    \, ,
\end{align}
we obtain
\begin{align}
\begin{pmatrix}
    (D_\rho\phi)^1\\
    (D_\rho\phi)^2\\
    (D_\rho\phi)^3
\end{pmatrix}
&=m_Z V
\begin{pmatrix}
    2U\Phi\cos\theta\\
    -2U\Phi\sin\theta\\
    \Phi'
\end{pmatrix}
\, , \qquad
\begin{pmatrix}
    (D_\theta\phi)^1\\
    (D_\theta\phi)^2\\
    (D_\theta\phi)^3
\end{pmatrix}
=-2VB\Phi
\begin{pmatrix}
    \sin\theta\\
    \cos\theta\\
    0
\end{pmatrix}
\, .
\label{eq:nonano:Dthetaphi}
\end{align}
Although $\phi^1=\phi^2=0$, their covariant derivatives need not
vanish because the charged gauge fields rotate the adjoint
orientation.
Accordingly, the adjoint kinetic energy density is given by
\begin{align}
    \varepsilon_\phi
    &=\frac12\sum_a\left[
        \bigl((D_\rho\phi)^a\bigr)^2
        +\frac{1}{\rho^2}\bigl((D_\theta\phi)^a\bigr)^2
      \right]
  =v^2m_Z^2\left[
        \frac{\eta}{4}\Phi'^2
        +\eta\Phi^2\left(U^2+\frac{B^2}{r^2}\right)
      \right]\, .
    \label{eq:nonano:phi-kinetic}
\end{align}

\subsection{Covariant derivative of the fundamental scalar}
\label{eq:nonano:fundamental}

The coordinate covariant derivatives are
\begin{align}
    D_\rho h
    =\left(   \partial_\rho-\frac{ig}{2}A_\rho^a\sigma^a
      \right)h
    \, ,
    \qquad
    D_\theta h
    =\left(
    \partial_\theta-\frac{ig}{2}A_\theta^a\sigma^a
      \right)h
    \, .
\end{align}
For the gauge ansatz above, the corresponding matrices are
\begin{align}
    A_\rho^a\sigma^a
    =\frac{2m_Z}{g}U
    \begin{pmatrix}
          0&-ie^{i\theta}\\
          ie^{-i\theta}&0
      \end{pmatrix}
    \, ,
    \qquad    A_\theta^a\sigma^a
    =\frac{2}{g}
    \begin{pmatrix}
    Z&Be^{i\theta}\\
          Be^{-i\theta}&-Z
      \end{pmatrix}
    \, .
\end{align}
It follows that
\begin{align}
    D_\rho h
    =vm_Z  \begin{pmatrix}
          (f'-Us)e^{i\theta}\\
          s'+Uf
      \end{pmatrix}
    \, ,
\qquad    
    D_\theta h
    =iv
  \begin{pmatrix}
          \qty((1-Z)f-Bs)e^{i\theta}\\
          -Bf+Zs
      \end{pmatrix}
    \, .  \label{eq:nonano:Dthetah}
\end{align}
The kinetic energy of the doublet scalar is
\begin{align}
    \varepsilon_h
    &=(D_\rho h)^\dagger D_\rho h
      +\frac{1}{\rho^2}(D_\theta h)^\dagger D_\theta h
    \nonumber\\
    &=v^2m_Z^2
      \left[
          \qty(f'-Us)^2+(s'+Uf)^2 +\frac{((1-Z)f-Bs)^2+(Bf-Zs)^2}{r^2}
      \right]
    \, .
\label{eq:nonano:h-kinetic}
\end{align}
Thus, the profiles $U$ and $B$  mix the two doublet components in the radial and angular covariant derivatives, respectively.

\subsection{Scalar potential}
\label{eq:nonano:potential}

The scalar invariants reduce to
\begin{align}
    h^\dagger h &= v^2(f^2+s^2)\, ,
    \qquad \phi^a\phi^a = V^2\Phi^2\, .
\end{align}
The doublet and adjoint self-interactions therefore become
\begin{align}
    V_h
    &= \lambda(h^\dagger h-v^2)^2
     = \lambda v^4(f^2+s^2-1)^2\, ,
    \label{eq:nonano:Vh}\\
    V_\phi
    &= \widetilde\lambda(\phi^a\phi^a-V^2)^2
     = \widetilde\lambda V^4(\Phi^2-1)^2\, .
    \label{eq:nonano:Vphi}
\end{align}
For the portal interaction, we have
\begin{align}
    (\phi^a\sigma^a-V\mathbf{1}_2)h
    &= vV
    \begin{pmatrix}
        (\Phi-1)f e^{i\theta}\\
        -(\Phi+1)s
    \end{pmatrix}\, ,
\end{align}
which gives
\begin{align}
    V_{\mathrm{portal}}
    &= \frac{\gamma}{4}
        \left|(\phi^a\sigma^a-V\mathbf{1}_2)h\right|^2
    \nonumber\\
    &= \frac{\gamma v^2 V^2}{4}
        \left[(\Phi-1)^2f^2+(\Phi+1)^2s^2\right]\, .
    \label{eq:nonano:Vportal}
\end{align}
The full potential $V(h,\phi)=V_h+V_\phi+V_{\mathrm{portal}}$ vanishes in the vacuum. In dimensionless form, it is
\begin{align}
    \mathcal W(f,s,\Phi)=\frac{V(h,\phi)}{v^2m_Z^2}
    &= \frac{\beta_S}{4}(f^2+s^2-1)^2
     + \frac{\beta_M\eta^2}{16}(\Phi^2-1)^2
    + \frac{\alpha}{4}
        \left[(\Phi-1)^2f^2+(\Phi+1)^2s^2\right]\, .
    \label{eq:nonano:W}
\end{align}

\subsection{Radial tension functional}
\label{eq:nonano:tension}

All contributions to the energy density are independent of
$\theta$. Integrating over the transverse plane gives
\begin{align}
  \mu_{\text{c.c.}}
  &= 2\pi\int_0^\infty \rho\,d\rho\,
     \left[
       \varepsilon_A+\varepsilon_h+\varepsilon_\phi+V(h,\phi)
     \right]
   = 2\pi v^2 T_{\text{c.c.}}\, ,\\
  T_{\text{c.c.}}
  &= \int_0^\infty r\,dr\,\mathcal E(r)\, .
  \label{eq:nonano:T-appendix}
\end{align}
The adjoint profile is $\phi^3=V\Phi(r)$, with $\Phi(\infty)=1$.
We use the same parameter as in the main text,
\begin{align}
  \eta=\frac{m_W^2}{m_Z^2}=\frac{2V^2}{v^2}\, ,
  \qquad \frac{V}{v}=\sqrt{\frac{\eta}{2}}\, .
\end{align}
Combining the contributions above, we obtain
\begin{align}
  \mathcal E
  &=(f'-Us)^2+(s'+Uf)^2
    \nonumber\\
  &\quad+\frac{1}{r^2}\Big[
      \big((1-Z)f-Bs\big)^2+(Bf-Zs)^2
      +\big(B'+(2Z-1)U\big)^2+(Z'-2BU)^2
    \Big]
    \nonumber\\
  &\quad+\frac{\eta}{4}
    \left[
      \Phi'^2+4\Phi^2\left(U^2+\frac{B^2}{r^2}\right)
    \right]
    +\mathcal W(f,s,\Phi)\, .
  \label{eq:nonano:energy-density}
\end{align}
In the embedded ANO limit $s=B=U=0$ and $\Phi=1$, this functional
reproduces the ANO string tension in Eq.\,\eqref{ano:eq:tension}.

\subsection{The constrained solution and its leading correction}
\label{app:limiting tension}
In the limit $\beta_S\to\infty$, we consider constrained profile functions $f=\sin\zeta$ and $s=\cos\zeta$ with $\zeta(r)$ so that $f^2+s^2=1$. 
Then, the constrained energy density is given by
\begin{align}
    \mathcal E\big|_{\beta_S=\infty}
    &=\mathcal J
    +\frac{\eta}{4}\Phi'^2
    +\eta\Phi^2\left(U^2+\frac{B^2}{r^2}\right)
    +\frac{[B'+(2Z-1)U]^2+(Z'-2BU)^2}{r^2}
    +\frac{\beta_M\eta^2}{16}(\Phi^2-1)^2\, ,
    \label{na:eq:large-beta-energy}
\end{align}
where
\begin{align}
    \mathcal J
    &=(\zeta'-U)^2
    +\frac{(Z-\sin^2\zeta)^2+(B-\sin\zeta\cos\zeta)^2}{r^2}
    +\frac{\alpha}{4}\left(\Phi^2+1+2\Phi\cos 2\zeta\right)\, .
    \label{na:eq:large-beta-norm}
\end{align}
Here a prime denotes $d/dr$. 

The profiles obey the boundary conditions
\begin{align}
    &\zeta(0)=0\, , \qquad \Phi'(0)=0\, , \qquad Z(0)=B(0)=0\, ,
    \nonumber\\
    &\zeta(\infty)=\frac{\pi}{2}\, , \qquad \Phi(\infty)=1\, ,
    \qquad Z(\infty)=1\, , \qquad B(\infty)=0\, .
    \label{na:eq:large-beta-boundary}
\end{align}
In particular, $\zeta(0)=0$ gives the limiting core amplitude $q=s(0)=1$. Again, $U$ enters the energy density algebraically, and hence, its stationarity condition gives
\begin{align}
    U\big|_{\beta_S=\infty}
    &=
    \frac{\zeta'-\bigl[(2Z-1)B'-2BZ'\bigr]/r^2}
         {1+\eta\Phi^2+\bigl[(2Z-1)^2+4B^2\bigr]/r^2}\, .
    \label{na:eq:large-beta-U}
\end{align}
The limiting tension is obtained by integrating the energy density on the solution of this boundary-value problem,
\begin{align}
    T\big|_{\beta_S=\infty}(\alpha,\beta_M,\eta)
    &=\int_0^\infty r\,dr\,\mathcal E\big|_{\beta_S=\infty}\, .
    \label{na:eq:large-beta-plateau}
\end{align}

To obtain the leading correction, restore the doublet norm profile $\kappa(r)$ with which $f=\kappa\sin\zeta$ and $s=\kappa\cos\zeta$. 
The terms that depend on $\kappa$ are
\begin{align}
    \mathcal E_\kappa
    &=\kappa'^2+\kappa^2\mathcal J
    +\frac{\beta_S}{4}(\kappa^2-1)^2\, .
\end{align}
For a regular expansion in $1/\beta_S$, the gradient term $\kappa'^2$ is of order $\beta_S^{-2}$. Minimizing the remaining terms with respect to $\kappa^2$ gives
\begin{align}
    \kappa^2
    &=1-\frac{2\mathcal J\big|_{\beta_S=\infty}}{\beta_S}
    +\order{\beta_S^{-2}}\, .
\end{align}
Substituting this expression lowers the energy density by $\mathcal J^2\big|_{\beta_S=\infty}/\beta_S$ at leading order. The order-$\beta_S^{-1}$ shifts in the other profiles affect the tension only at order $\beta_S^{-2}$, since the constrained solution is stationary. The coefficient of the leading tension reduction is therefore
\begin{align}
    \mathcal K\big|_{\beta_S=\infty}
    &=\int_0^\infty r\,dr\,\mathcal J^2\big|_{\beta_S=\infty}>0\, .
    \label{na:eq:large-beta-tension-expansion}
\end{align}
Thus, the tension approaches its limiting value from below as in Eq.\,\eqref{eq:constrained tension}.

\section{Details of Classical Stability Analysis}
\label{app:stability}
In Sec.\,\ref{sec:nonano-negative-modes},
we discussed the classical stability of the core-condensed string.
This appendix provides further technical details of that analysis.

\subsection{Gauge fixing and the physical negative modes}
\label{subsec:nonano-gauge-fixing}

For the classical stability analysis, we introduce the following gauge fixing term~\cite{Goodband:1995rt,Goodband:1995he},
\begin{align}
 \mathcal Q_{\mathrm{gf}}[u]
 &=\mathcal Q[u]
 +\frac12\int d^2x\,\mathcal C^a[u]\mathcal C^a[u]\, .
 \label{eq:na-stab-gauge-fixed-energy}
\end{align}
Here, the functional $\mathcal{C}^a$ is defined by,
\begin{align}
 \mathcal C^a[u]
 &=(\bar D_i a_i)^a+g(\bar\phi\times\xi)^a
 -2g\operatorname{Im}(\bar h^\dagger T^a\psi)\, ,
 \label{eq:na-stab-background-gauge}
\end{align}
for the $a$-th adjoint component.
The kinetic mixing term between $a_i$ and the scalar fields in 
Eq.\,\eqref{eq:na-stab-full-quadratic-form}
are canceled,
\begin{align}
&
\mathcal{Q}_{\mathrm{gf}}\big|_{\mathrm{mix}}
=\int d^2x\qty{
\partial_i\qty(a_i^a\qty(g(\bar\phi\times\xi)^a
-2g\operatorname{Im}(\bar h^\dagger T^a\psi)))
+2g(\bar D_i\bar\phi)\cdot(a_i\times\xi)
+4g\,a_i^a\operatorname{Im}
 \bigl[(\bar D_i\bar h)^\dagger T^a\psi\bigr]}\, ,
 \label{eq:mixing}
\end{align}
Unlike the case of a spacetime-independent background,
mixing terms proportional to gradients of the background fields remain.
This gauge-fixing term is invariant under background gauge transformations and thus implements a background-field gauge.

Notice that every negative eigenmode automatically
satisfies $\mathcal C[u]=0$ and represents a physical instability
of the original theory.
To establish this statement, let us consider an infinitesimal gauge
transformation with parameter $\vartheta^a(x,y)$.
Its tangent vector at the background is
\begin{align}
 \mathcal G\vartheta
 =\left(\bar D_i\vartheta\, ,\;
 g\bar\phi\times\vartheta\, ,\;
 ig\vartheta^aT^a\bar h\right)\, .
 \label{eq:na-stab-gauge-generator}
\end{align}
We restrict to gauge parameters that preserve the asymptotic boundary
conditions and for which the boundary terms in integrations by parts
vanish.
With the inner product associated with
Eq.\,\eqref{eq:na-stab-kinetic-norm}, one finds%
\footnote{
Here, $\mathcal{G}^{\dagger}$ is defined by
$
\langle\mathcal G\vartheta,u\rangle
=
\langle\vartheta,\mathcal G^\dagger u\rangle
$.
The orthogonality of the fluctuations to the gauge orbits  
$\langle\mathcal G\vartheta,u\rangle=0$
for all $\vartheta$
amounts to $
\mathcal G^\dagger u=0$, and hence,
$\mathcal C[u]=0$.
}
\begin{align}
 \mathcal C[u]&=-\mathcal G^\dagger u\, .
 \label{eq:na-stab-gauge-adjoint}
\end{align}
Thus $\mathcal C[u]=0$ selects fluctuations orthogonal to the
gauge directions.

Now, let us consider an operator which works on a  gauge orbit $\vartheta$,
\begin{align}
 \mathcal M^{ab}
 =(\mathcal G^\dagger\mathcal G)^{ab}=-(\bar D_i\bar D_i)^{ab}
 +g^2\left[(\bar\phi\cdot\bar\phi)\delta^{ab}
            -\bar\phi^a\bar\phi^b\right]
 +\frac{g^2}{2}(\bar h^\dagger\bar h)\delta^{ab}\, .
 \label{eq:na-stab-ghost-operator}
\end{align}
It is nonnegative, since
\begin{align}
 \langle\vartheta,\mathcal M\vartheta\rangle
 &=\int d^2x\left[
 |\bar D_i\vartheta|^2
 +g^2|\bar\phi\times\vartheta|^2
 +\frac{g^2}{2}|\bar h|^2|\vartheta|^2
 \right]\ge0\, .
 \label{eq:na-stab-ghost-positivity}
\end{align}
In particular, a pure gauge fluctuation, 
$u= \mathcal{G} \vartheta$, satisfies
$\mathcal C[\mathcal G\vartheta]=-\mathcal M\vartheta$.

On a stationary background, gauge invariance implies%
\footnote{The identity $\mathcal{HG}=0$ requires the background to satisfy the full Euler–Lagrange equations.}
\begin{align}
 \mathcal H\mathcal G\vartheta=0\, ,
 \label{eq:na-stab-gauge-null-direction}
\end{align}
for any $\vartheta$.
Notice that the Hessian of
Eq.\,\eqref{eq:na-stab-gauge-fixed-energy} can be expressed as,
\begin{align}
 \mathcal H_{\mathrm{gf}}
 &=\mathcal H+\mathcal G\mathcal G^\dagger\, .
 \label{eq:na-stab-gauge-fixed-hessian}
\end{align}
Thus, a pure gauge fluctuation has nonnegative quadratic energy,
\begin{align}
 \mathcal Q_{\mathrm{gf}}[\mathcal G\vartheta]
 &=\frac12\langle  \mathcal{G}\vartheta,
 \mathcal{G}
 \mathcal{G}^\dagger \mathcal{G}\vartheta \rangle = 
\frac{1}{2} \langle \mathcal{M}\vartheta,
 \mathcal{M}\vartheta\rangle
 \, \ge0\, .
 \label{eq:na-stab-gauge-penalty}
\end{align}

Next, let us consider an eigenmode of the Hessian,
$\mathcal H_{\mathrm{gf}}u=\Lambda u$.
Self-adjointness of $\mathcal H$, together with
$\mathcal H\mathcal G=\mathcal G^{\dagger}\mathcal H = 0$, gives
\begin{align}
 (\mathcal M-\Lambda)\mathcal G^\dagger u=0\, .
 \label{eq:na-stab-negative-is-physical}
\end{align}
For  negative modes, $\Lambda<0$, nonnegativity of $\mathcal M$ requires
$\mathcal G^\dagger u=0$.
The gauge-fixing term therefore vanishes on every negative
eigenmode, and
\begin{align}
 \mathcal H_{\mathrm{gf}}u
 =\mathcal H u
 =\Lambda u\, ,
\end{align}
for $\Lambda < 0$.
Conversely, every negative eigenmode of the original Hessian is
orthogonal to the gauge directions and remains an eigenmode of
$\mathcal H_{\mathrm{gf}}$ with the same eigenvalue.

\subsection{Longitudinal and temporal fluctuations and physical time evolution}
In subsection~\,\ref{subsec:nonano-quadratic-energy},
we considered the transverse fluctuation of the gauge fields. 
Here, we discuss the longitudinal and temporal gauge fluctuations,
$a_z^a$ and $a_t^a$.

Since the background is translationally invariant along the $z$ axis
and satisfies $\bar A_z^a=0$, the linear variations at $k_z=0$ are
\begin{align}
&f_{iz}=\bar D_i a_z\, ,
 \notag\\
 &c_z=g a_z\times\bar\phi\, ,
 \notag\\
 &d_z=-ig a_z^aT^a\bar h\, ,
 \label{eq:na-stab-z-linear-variations}
\end{align}
where $i=x,y$.
The corresponding background quantities
$\bar F_{iz}$, $\bar D_z\bar\phi$, and $\bar D_z\bar h$ vanish.
Consequently, $a_z^a$ decouples from the other fluctuations
at quadratic order, with quadratic energy
\begin{align}
 \mathcal Q_z[a_z]
 &=\frac12\int d^2x\left[
 |\bar D_i a_z|^2
 +g^2|\bar\phi\times a_z|^2
 +\frac{g^2}{2}|\bar h|^2|a_z|^2
 \right]
 =\frac12\langle a_z,\mathcal M a_z\rangle
 \ge0\, .
 \label{eq:na-stab-z-positivity}
\end{align}
Thus the $a_z^a$ sector contains no negative modes, and we may set
$a_z^a=0$ when identifying negative modes at $k_z=0$.

For $k_z =0$, $a_z^a=0$ but 
$a_t^a\neq 0$, 
the quadratic Lagrangian reads
\begin{align}
 L^{(2)}
 &=\frac12\int d^2x\left[
 \sum_{i=x,y}
 \qty(\dot a_i-\bar D_i a_t)^2
 +\qty(\dot\xi-g\bar\phi\times a_t)^2
 +2|\dot\psi-ig a_t^aT^a\bar h|^2
 \right]-\mathcal Q[u]\, ,
 \label{eq:na-stab-temporal-kinetic}
\end{align}
where a dot denotes $d/dt$.
Consider an eigenmode
$\mathcal H_{\mathrm{gf}}u_\Lambda=\Lambda u_\Lambda$
with $\Lambda<0$.
As established in the preceding subsection,
Eq.\,\eqref{eq:na-stab-negative-is-physical} implies
$\mathcal G^\dagger u_\Lambda=0$ and hence
$\mathcal H u_\Lambda=\Lambda u_\Lambda$.
For the corresponding time-dependent fluctuation
$u(t,x,y)=c(t)u_\Lambda(x,y)$, the static background therefore gives
\begin{align}
 \mathcal G^\dagger\dot u
 =\dot c(t)\,\mathcal G^\dagger u_\Lambda=0\, .
\end{align}
Varying Eq.\,\eqref{eq:na-stab-temporal-kinetic} with respect to
$a_t$ yields the linearized Gauss law,
\begin{align}
 &\mathcal G^\dagger(\dot u-\mathcal G a_t)=0 \,\Longrightarrow\, \mathcal M a_t=\mathcal G^\dagger\dot u=0\, .
 \label{eq:na-stab-gauss-law}
\end{align}
For the negative mode under consideration, we may therefore set
$a_t=0$, consistently with the linearized Gauss law.%
\footnote{
For a general superposition of fluctuations, $a_t$ need not vanish.
However, its contribution to the linearized equation
$\ddot u-\mathcal G\dot a_t+\mathcal H u=0$
has vanishing projection onto a negative eigenmode $u_\Lambda$, since
$\langle u_\Lambda,\mathcal G\dot a_t\rangle
=\langle\mathcal G^\dagger u_\Lambda,\dot a_t\rangle=0$.
The projected amplitude
$c(t)\equiv
\langle u_\Lambda,u(t)\rangle/
\langle u_\Lambda,u_\Lambda\rangle$
therefore obeys $\ddot c+\Lambda c=0$,
independently of the other fluctuations.
}

The original quadratic Lagrangian for this mode consequently
reduces to
\begin{align}
 L_\Lambda^{(2)}
 &=\frac12\int d^2x\left[
 \sum_{i=x,y}\dot a_i^2
 +\dot\xi^2
 +2|\dot\psi|^2
 \right]-\mathcal Q[u]\ .
 \label{eq:na-stab-negative-mode-dynamics}
\end{align}
The mode amplitude thus obeys $\ddot c+\Lambda c=0$.
Therefore, every negative eigenvalue of $\mathcal H_{\mathrm{gf}}$
gives a physical mode growing as $\exp(\sqrt{-\Lambda}\,t)$.

Allowing for longitudinal dependence does not introduce an instability
that is absent at $k_z=0$.
The static straight background preserves Lorentz invariance in
the $(t,z)$ plane, so a physical mode with transverse Hessian
eigenvalue $\Lambda$ obeys the dispersion relation
$\omega^2=k_z^2+\Lambda$.
Together with the nonnegativity of the $a_z^a$ sector established
above, this implies that the absence of negative eigenvalues at
$k_z=0$ excludes exponentially growing linear modes at any $k_z$.
In what follows, we focus on the transverse eigenvalue problem
at $k_z=0$ and suppress the time dependence, writing the fluctuation
profiles as $u(x,y)$.

\subsection{Angular decomposition and boundary conditions}
\label{subsec:nonano-angular-sectors}
\suppressfloats[t]

The background is invariant under a combined spatial rotation,
constant gauge transformation, and global $\mathrm{U}(1)_h$ transformation.
For an active spatial rotation through an angle $\vartheta_0$,
the compensating transformations are
\begin{align}
 G_{\vartheta_0}
=\exp(i\vartheta_0\sigma^3/2)\, ,
 \qquad
 h\rightarrow e^{i\vartheta_0/2}G_{\vartheta_0}h\, .
 \label{eq:na-stab-combined-rotation}
\end{align}
For example, the background doublet satisfies
\begin{align}
 e^{i\vartheta_0/2}G_{\vartheta_0}
 \bar h(\rho,\theta-\vartheta_0)
 &=\bar h(\rho,\theta)\, .
\end{align}
The angular-sector label $m$ refers to this combined symmetry.

To define the radial amplitudes, we first express the gauge-field
fluctuations in the polar basis,
\begin{align}
 &a_\rho
=\cos\theta\,a_x+\sin\theta\,a_y\, ,
 \notag\\
 &a_{\hat\theta}
 =-\sin\theta\,a_x+\cos\theta\,a_y\, ,
\end{align}
where $a_{\hat\theta}=a_\theta/\rho$.
In this rotating basis, $a_\rho$ and $a_{\hat\theta}$ transform as scalars under rotations about the $z$-axis.
We then remove the internal angular phases associated with the
combined gauge and global transformations. 
For a component $X$ with weight $w_X$ in Table.\,\ref{tab:na-stab-angular-weights}, the resulting quantity
$e^{-iw_X\theta}X(\rho,\theta)$ is expanded in ordinary Fourier modes,
\begin{align}
&X_m(r)
=\frac1{2\pi}\int_0^{2\pi}d\theta\,
 e^{-im\theta}e^{-iw_X\theta}
X(\rho,\theta)\, , \qquad r=m_Z\rho\, ,\notag \\
 & X(\rho,\theta)
 =\sum_{m\in\mathbb Z}
 e^{i(m+w_X)\theta}X_m(r)\, .
 \label{eq:na-stab-partial-waves}
\end{align}
The spatial basis rotation
has also been removed by using $a_\rho$ and $a_{\hat\theta}$.
The weights are fixed by the transformation law.

\begin{table}[t]
 \centering
 \caption{Internal winding weights in the polar basis.
 Here $i=\rho,\hat\theta$.
 Conjugate doublet components carry the opposite weights.}
 \begin{tabular}{c|cccccc}
  Component $X$
  & $\psi_1$ & $\psi_2$
  & $\xi^\pm$ & $\xi^3$
  & $a_i^\pm$ & $a_i^3$\\
  \hline
  Weight $w_X$
  & $1$ & $0$ & $\pm1$ & $0$ & $\pm1$ & $0$
 \end{tabular}
 \label{tab:na-stab-angular-weights}
\end{table}

In the rotating basis, the coefficients of the quadratic operator are independent of $\theta$, so Fourier orthogonality decouples distinct $m$ sectors. In the original basis, components with different orbital harmonics can couple within the same $m$ sector.

At the origin, regularity is determined by smoothness of the
Cartesian fields for $r\to 0$.
A scalar component with orbital harmonic $n$ has the expansion
\begin{align}
 X_n(r) &=r^{|n|}\bigl(c_0+c_2r^2+\cdots\bigr)\, .
 \label{eq:na-stab-scalar-origin}
\end{align}
For the scalar amplitudes above, $n=m+w_X$.%
\footnote{For a field smooth in Cartesian coordinates near the
origin, the coefficient of $e^{in\theta}$ appearing in the Taylor expansion starts at order
$r^{|n|}$ or higher.}

For vector fluctuations, the Cartesian helicity components are
\begin{align}
 a_\pm^{(q)}
 &=\frac{a_x^{(q)}\pm ia_y^{(q)}}{\sqrt2}
=\frac{e^{\pm i\theta}}{\sqrt2}
 \left(a_\rho^{(q)}\pm ia_{\hat\theta}^{(q)}\right)\, ,
 \qquad q=+,-,3\, .
\end{align}
Their orbital harmonics are $n=m+w_q\pm1$, where
$(w_+,w_-,w_3)=(1,-1,0)$.
Consequently, the regular radial combinations satisfy
\begin{align}
 a_{\rho,m}^{(q)}\pm ia_{\hat\theta,m}^{(q)}
 &=r^{|m+w_q\pm1|}
 \bigl(c_0+c_2r^2+\cdots\bigr)\, .
 \label{eq:na-stab-vector-origin}
\end{align}
The coefficients in these expansions may differ between components.

We also require the finite norm, $\langle u,u\rangle<\infty$, which provides 
the boundary condition at infinity.
For localized negative modes, the infinite radial domain can be
approximated by $0\le r\le R$, with homogeneous Dirichlet conditions
$u_m(R)=0$ for a large enough $R$.%
\footnote{Convergence of the eigenvalues must be checked as $R$ increases.}
Together with regularity at the origin, these conditions define
a self-adjoint coupled radial differential eigenvalue problem
in each angular sector $m$.

\subsection{Real scalar
representation and the rotating frame}
We give a closed matrix form of the thirteen coupled homogeneous
radial differential equations following from
Eqs.\,\eqref{eq:na-stab-full-quadratic-form}--\eqref{eq:na-stab-quadratic-potential}
and the gauge-fixing term in Eq.\,\eqref{eq:na-stab-gauge-fixed-energy}.
We take $k_z=0$ and $a_t^a=a_z^a=0$.

For a complex doublet $w$, define its real representation by
\begin{align}
\mathcal{R}_d(w)
 &=\sqrt2\, (\operatorname{Re}w_1,\operatorname{Im}w_1,
\operatorname{Re}w_2,\operatorname{Im}w_2)^T\, .
\end{align}
For a complex $2\times2$ matrix $Q$, let $R(Q)$ denote the real
$4\times4$ matrix whose $2\times2$ blocks are
\begin{align}
 [R(Q)]_{AB}
 &=\begin{pmatrix}
 \operatorname{Re}Q_{AB}&-\operatorname{Im}Q_{AB}\\
 \operatorname{Im}Q_{AB}& \operatorname{Re}Q_{AB}
 \end{pmatrix}\, ,
 \qquad A,B=1,2\, .
 \label{eq: R matrix}
\end{align}
These definitions give $\mathcal{R}_d(Qw)=R(Q)\mathcal{R}_d(w)$.
For each $a=1,2,3$, let us define the real antisymmetric $\mathrm{SU}(2)$ generators
\begin{align}
 K_a^{\mathrm{A}}\xi
 =\boldsymbol e_a\times\xi\, ,
 \qquad
 K_a^{\mathrm{S}}
=\operatorname{diag}\bigl(K_a^{\mathrm{A}},R(-iT^a)\bigr)\, ,
 \label{eq:app-na-real-generators}
\end{align}
where $K_a^{\mathrm{A}}$ and $K_a^{\mathrm{S}}$ are $3\times3$ and
$7\times7$ matrices, respectively.
Here $\boldsymbol e_a$ is the Cartesian unit vector in the internal
adjoint space, and $T^a=\sigma^a/2$.
The labels ${\mathrm{A}}$ and ${\mathrm{S}}$ refer to the adjoint space
and the full scalar space, respectively.

The generators of the background's angular dependence are
\begin{alignat}{2}
 &J_{\mathrm{A}}=-K_3^{\mathrm{A}}\, ,
 &&\qquad
 J_{\mathrm{S}}
 =\operatorname{diag}\left(
 J_{\mathrm{A}},
 \begin{pmatrix}0&-1\\1&0\end{pmatrix},
 \boldsymbol0_{2\times2}\right)\, ,
 \notag\\
 &O_{\mathrm{A}}(\theta)=e^{\theta J_{\mathrm{A}}}\, ,
 &&\qquad
 O_{\mathrm{S}}(\theta)=e^{\theta J_{\mathrm{S}}}\, .
 \label{eq:app-na-angular-generators}
\end{alignat}
The $7\times7$ matrix $J_{\mathrm{S}}$ acts on the three adjoint
and four real doublet coordinates.
With the convention $X^\pm=(X^1\mp iX^2)/\sqrt2$,
the adjoint components have weights $(w_+,w_-,w_3)=(1,-1,0)$.
The doublet has weights $(1,0)$, and its conjugate has
weights $(-1,0)$.

When writing radial coefficients, $\bar A_i(r)$, $\bar\phi(r)$,
and $\bar h(r)$ denote the background fields evaluated at
$(\rho,\theta)=(r/m_Z,0)$.
Their angular dependence in the polar basis is restored by
$O_{\mathrm{A}}$ and $O_{\mathrm{S}}$.
In particular, $\bar A_{\hat\theta}=\bar A_\theta/\rho$ is the
physical azimuthal component.
For matrix bookkeeping, collect the background scalars into
\begin{align}
 \bar S(r)
 &=\begin{pmatrix}
 \bar\phi(r)\\[2pt]
\mathcal{R}_d(\bar h(r))
 \end{pmatrix}\, .
 \label{eq:app-na-radial-background}
\end{align}

To display a single angular sector, we complexify the real
fluctuation space and write its contribution as (see Eq.\,\eqref{eq:na-stab-partial-waves})
\begin{align}
 a_i^{[m]}(\rho,\theta)
 &=O_{\mathrm{A}}(\theta)e^{im\theta}a_{i,m}(r)\, ,
 \qquad i=\rho,\hat\theta\, ,
 \notag\\
 \xi^{[m]}(\rho,\theta)
 &=O_{\mathrm{A}}(\theta)e^{im\theta}\xi_m(r)\, ,
 \notag\\
 \psi_{\mathrm{R}}^{[m]}(\rho,\theta)
 &=O_\psi(\theta)e^{im\theta}\psi_{{\mathrm{R}},m}(r)\, ,
 \label{eq:app-na-sector-amplitudes}
\end{align}
where $O_\psi$ is the $4\times4$ doublet block of $O_{\mathrm{S}}$,
and the real doublet coordinates are 
\begin{align}
 \psi_{\mathrm{R}}
 &=\mathcal{R}_d(\psi)
 =\sqrt2\,
 (\operatorname{Re}\psi_1,\operatorname{Im}\psi_1,
  \operatorname{Re}\psi_2,\operatorname{Im}\psi_2)^T\, .
\end{align}
Although $\psi_{\mathrm{R}}$ is real in position space,
its radial Fourier amplitudes $\psi_{{\mathrm{R}},m}$ are generally
complex.
The reality condition on the full fluctuation vector is
$u_{-m}=u_m^*$.
Thus, physical real fluctuations are reconstructed by combining
the $m$ and $-m$ sectors; for $m=0$, the radial amplitudes
can be taken to be real.

The radial fluctuation vector in a given sector is
\begin{align}
 u_m
 &=(a_{\rho,m},a_{\hat\theta,m},\xi_m,\psi_{{\mathrm{R}},m})\, .
\end{align}
It contains thirteen generally complex radial amplitudes,
corresponding to the $3+3+3+4=13$ real field components
before Fourier decomposition.
All amplitudes retain their original physical field units.
\subsection{Radial operators and coefficient matrices}

For $E={\mathrm{A}},{\mathrm{S}}$, we define the derivative operators,
\begin{alignat}{2}
 &D_E
 =\frac{d}{dr}+\frac{g}{m_Z}\bar A_\rho^a K_a^E\, ,
 &&\qquad
 L_{E,m}
 =im\boldsymbol1_E+J_E+g\bar A_\theta^a K_a^E\, ,
 \notag\\
 &\Delta_{E,m}
 =D_E^2+\frac1rD_E+\frac1{r^2}L_{E,m}^2\, ,
 \label{eq:app-na-radial-operators}
\end{alignat}
where $K^E$ and  $J_E$ are 
defined in Eqs.\,\eqref{eq:app-na-real-generators} and \eqref{eq:app-na-angular-generators}.
The unit matrices are $\boldsymbol1_{\mathrm{A}}=\boldsymbol1_3$ and
$\boldsymbol1_{\mathrm{S}}=\boldsymbol1_7$, respectively.
These operators act on three-component vectors for $E={\mathrm{A}}$
and seven-component vectors for $E={\mathrm{S}}$.
Repeated gauge indices $a$ are summed over $a=1,2,3$.
The matrices $K_a^E$ and $J_E$ are defined in
Eqs.\,\eqref{eq:app-na-real-generators}
and \eqref{eq:app-na-angular-generators}, respectively.
We use the coordinate component
$\bar A_\theta=(r/m_Z)\bar A_{\hat\theta}$.

The background scalar covariant gradients are
\begin{align}
 \bar S_{;i}
 &=\left.
 \begin{pmatrix}
 \bar D_i\bar\phi\\[2pt]
 \mathcal R_d(\bar D_i\bar h)
 \end{pmatrix}
 \right|_{\theta=0}\, ,
 \qquad i=\rho,\hat\theta\, .
 \label{eq:app-na-background-gradients}
\end{align}
They can be evaluated from the radial backgrounds as
\begin{align}
 \bar S_{;\rho}
 &=m_ZD_{\mathrm{S}}\bar S\, ,
 \notag\\
 \bar S_{;\hat\theta}
 &=\frac{m_Z}{r}
 \left(J_{\mathrm{S}}+g\bar A_\theta^aK_a^{\mathrm{S}}\right)\bar S\, .
\end{align}
The $J_{\mathrm{S}}$ term arises from the angular derivative
$\rho^{-1}\partial_\theta$ acting on
$O_{\mathrm{S}}(\theta)\bar S(r)$.

For each internal gauge index $a=1,2,3$,
$K_a^{\mathrm{S}}\bar S$ is a seven-component vector.
Define the coefficient matrices $p$ and $\Pi_i$ by
\begin{align}
 p_{Ia}
 &=-\frac{g}{m_Z}(K_a^{\mathrm{S}}\bar S)_I\, ,
 &
 (\Pi_i)_{aI}
 &=-\frac{2g}{m_Z^2}(K_a^{\mathrm{S}}\bar S_{;i})_I\, ,
 \label{eq:app-na-mixing-matrices}
\end{align}
where $I=1,\ldots,7$ labels the real scalar coordinates,
$a=1,2,3$ labels the gauge generators, and
$i=\rho,\hat\theta$ labels the transverse spatial directions.
Thus $p$ maps the gauge-parameter space to the scalar space,
whereas $\Pi_i$ maps the scalar space to the adjoint space.

Split these matrices according to the original scalar fields:
\begin{align}
 p
 &=\begin{pmatrix}p_\xi\\p_\psi\end{pmatrix}\, ,
 &
 \Pi_i
 &=\begin{pmatrix}\Pi_{i\xi}, \Pi_{i\psi}\end{pmatrix}\, .
\end{align}
Here $p_\xi$ and $p_\psi$ have dimensions $3\times3$
and $4\times3$, respectively, while $\Pi_{i\xi}$ and
$\Pi_{i\psi}$ have dimensions $3\times3$ and $3\times4$.
Their columns and rows are explicitly
\begin{align}
 (p_\xi)_{\cdot a}
 &=\frac{g}{m_Z}\bar\phi\times\boldsymbol e_a\, ,
 &
 (p_\psi)_{\cdot a}
 &=\frac{g}{m_Z}\mathcal R_d(iT^a\bar h)\, ,
 \notag\\
 (\Pi_{i\xi})_{a\cdot}
 &=-\frac{2g}{m_Z^2}
 (\boldsymbol e_a\times\bar D_i\bar\phi)^T\, ,
 &
 (\Pi_{i\psi})_{a\cdot}
 &=-\frac{2g}{m_Z^2}
 \mathcal R_d(-iT^a\bar D_i\bar h)^T\, .
\end{align}
All background quantities in these expressions are evaluated
at $\theta=0$.

The dimensionless $3\times 3$ gauge-field mass matrix is
\begin{align}
 W_{ab}
 &=(p^Tp)_{ab}
 =\sum_{I=1}^{7}p_{Ia}p_{Ib}
 \notag\\
 &=\frac{g^2}{m_Z^2}\left[
 (\bar\phi\cdot\bar\phi)\delta_{ab}
 -\bar\phi^a\bar\phi^b
 +\frac12(\bar h^\dagger\bar h)\delta_{ab}
 \right]\, .
 \label{eq:app-na-gauge-mass}
\end{align}
It originates from the terms quadratic in the gauge-field
fluctuations in $\frac12c_i\cdot c_i$ and $d_i^\dagger d_i$
in Eq.\,\eqref{eq:na-stab-full-quadratic-form}.
The matrices $\Pi_i$ describe the residual gauge--scalar mixing
proportional to background scalar covariant gradients
in Eq.\,\eqref{eq:mixing}.

With the scalar normalization introduced above,
the dimensionless Hessian of the scalar potential has the
block form
\begin{align}
 U
 &=\begin{pmatrix}
 U_{\xi\xi}&U_{\xi\psi}\\
 U_{\xi\psi}^T&U_{\psi\psi}
 \end{pmatrix}\, ,
 \notag\\
 (U_{\xi\xi})_{ab}
 &=\frac1{m_Z^2}\left[
 8\widetilde\lambda\bar\phi^a\bar\phi^b
 +4\widetilde\lambda
   (\bar\phi\cdot\bar\phi-V^2)\delta_{ab}
 +\frac\gamma2(\bar h^\dagger\bar h)\delta_{ab}
 \right]\, ,
 \notag\\
 (U_{\xi\psi})_{a}
 &=\frac\gamma{2m_Z^2}
 \mathcal R_d\!\left[
 (\bar\phi^a\boldsymbol1_2-V\sigma^a)\bar h
 \right]^T\, ,
 \notag\\
 U_{\psi\psi}
&=\frac1{m_Z^2}\left[
 2\lambda\mathcal R_d(\bar h)\mathcal R_d(\bar h)^T
 +2\lambda(\bar h^\dagger\bar h-v^2)\boldsymbol1_4
 +\frac\gamma4R(\bar K^2)
 \right]\, .
 \label{eq:app-na-potential-hessian}
\end{align}
The blocks $U_{\xi\xi}$, $U_{\xi\psi}$, and $U_{\psi\psi}$ have dimensions $3\times3$, $3\times4$, and $4\times4$, respectively.
Here, $R$ is defined in Eq.\,\eqref{eq: R matrix}, and we defined $2\times 2$ matrix, 
\begin{align}
 \bar K
 &=\bar\phi^a\sigma^a-V\boldsymbol1_2\, .
\end{align}
These expressions correspond to the quadratic potential
in Eq.\,\eqref{eq:na-stab-quadratic-potential}.
\subsection{The thirteen homogeneous radial equations}
\label{app:na-m-sector-equations}
Define the dimensionless Hessian eigenvalue by
$\hat\Lambda=\Lambda/m_Z^2$.
We denote the four-dimensional real doublet block of
$\Delta_{{\mathrm{S}},m}$ by $\Delta_{\psi,m}$, so that
\begin{align}
 \Delta_{{\mathrm{S}},m}
 &=\operatorname{diag}
 \bigl(\Delta_{{\mathrm{A}},m},\Delta_{\psi,m}\bigr)\, .
 \label{eq:Delta}
\end{align}
For every integer $m$, the complete gauge-fixed equations are
\begin{align}
 0={}&
 \left[-\Delta_{{\mathrm{A}},m}
 +\frac1{r^2}\boldsymbol1_3
 +W-\hat\Lambda\boldsymbol1_3\right]a_{\rho,m}
+\left[\frac{2}{r^2}L_{{\mathrm{A}},m}
 -\frac{2g}{m_Zr}\bar F_{\rho\theta}\times\right]
 a_{\hat\theta,m}
 +\Pi_{\rho\xi}\xi_m
 +\Pi_{\rho\psi}\psi_{{\mathrm{R}},m}\, ,
 \label{eq:app-na-radial-gauge-rho}\\
 0={}&
 \left[-\Delta_{{\mathrm{A}},m}
 +\frac1{r^2}\boldsymbol1_3
 +W-\hat\Lambda\boldsymbol1_3\right]a_{\hat\theta,m}
+\left[-\frac{2}{r^2}L_{{\mathrm{A}},m}
 +\frac{2g}{m_Zr}\bar F_{\rho\theta}\times\right]
 a_{\rho,m}
 +\Pi_{\hat\theta\xi}\xi_m
 +\Pi_{\hat\theta\psi}\psi_{{\mathrm{R}},m}\, ,
 \label{eq:app-na-radial-gauge-theta}\\
 0={}&
 \left[-\Delta_{{\mathrm{A}},m}
 +U_{\xi\xi}+p_\xi p_\xi^T
 -\hat\Lambda\boldsymbol1_3\right]\xi_m
+\Pi_{\rho\xi}^Ta_{\rho,m}
 +\Pi_{\hat\theta\xi}^Ta_{\hat\theta,m}
 +(U_{\xi\psi}+p_\xi p_\psi^T)\psi_{{\mathrm{R}},m}\, ,
 \label{eq:app-na-radial-scalars}\\
 0={}&
 \left[-\Delta_{\psi,m}
 +U_{\psi\psi}+p_\psi p_\psi^T
 -\hat\Lambda\boldsymbol1_4\right]\psi_{{\mathrm{R}},m}
+\Pi_{\rho\psi}^Ta_{\rho,m}
 +\Pi_{\hat\theta\psi}^Ta_{\hat\theta,m}
 +(U_{\xi\psi}^T+p_\psi p_\xi^T)\xi_m\, .
 \label{eq:app-na-radial-doublet}
\end{align}
Here $\bar F_{\rho\theta}\times$ denotes the linear map
$X\mapsto\bar F_{\rho\theta}\times X$.
The field strength retains its physical units and is evaluated
at $\theta=0$; in particular,
$\bar F_{\rho\theta}=(r/m_Z)\bar F_{\rho\hat\theta}$.

The adjoint radial amplitudes are column vectors,
\begin{align}
 a_{i,m}
 &=(a_{i,m}^1,a_{i,m}^2,a_{i,m}^3)^T\, ,
 \qquad i=\rho,\hat\theta\, ,
 \notag\\
 \xi_m
 &=(\xi_m^1,\xi_m^2,\xi_m^3)^T\, .
\end{align}
The four-component vector $\psi_{{\mathrm{R}},m}$ is defined
by the Fourier expansion in the rotating frame,
\begin{align}
 O_\psi(\theta)^{-1}\psi_{\mathrm{R}}(\rho,\theta)
 &=\sum_{m\in\mathbb Z}
 e^{im\theta}\psi_{{\mathrm{R}},m}(r)\, ,
\end{align}
(see Eqs.\,\eqref{eq:na-stab-partial-waves} and \eqref{eq:app-na-angular-generators}.)
All radial Fourier amplitudes are generally complex,
with $u_{-m}=u_m^*$ for physical real fluctuations.

The terms $p_\xi p_\xi^T$, $p_\xi p_\psi^T$,
and $p_\psi p_\psi^T$ arise from the purely scalar part
of the gauge-fixing term.
Their matrix products contract the gauge-generator index;
for example,
\begin{align}
 (p_\xi p_\psi^T)_{b\alpha}
 &=\sum_{a=1}^{3}
 (p_\xi)_{ba}(p_\psi)_{\alpha a}\, ,
 \qquad b=1,2,3\, ,\quad \alpha=1,\ldots,4\, .
\end{align}
The four vector equations above constitute thirteen coupled
homogeneous radial differential equations.
Their coefficient matrices are given explicitly in
Eqs.\,\eqref{eq:app-na-real-generators}--%
\eqref{eq:app-na-potential-hessian}.
The system has the same form in every angular sector $m$,
with all $m$ dependence entering through $L_{E,m}$
and the corresponding operators $\Delta_{E,m}$.

\subsection{Stability at high angular momentum}
\label{app: higher momentum}
For a smooth stationary unit-winding background on the regular branch
with $\eta>0$ and $\Phi>0$, we show that nonnegativity of the
$m=2$ transverse Hessian excludes negative modes in all sectors
$|m|>2$. The comparison uses the full gauge-fixed Hessian.

The angular terms in Eq.\,\eqref{eq:app-na-radial-operators} give
\begin{align}
    \widehat{\mathcal H}_m
    =\widehat{\mathcal H}_{\rm rest}-\frac{L_m^2}{r^2}\, .
    \label{eq:nonano-high-m-hessian}
\end{align}
Here $L_m$ is the full $13\times13$ angular operator, while $\widehat{\mathcal H}_{\rm rest}$ is independent of $m$.%
\footnote{This is one of the advantages of the gauge fixing term in Eq.\,\eqref{eq:na-stab-gauge-fixed-energy}.}

Let us express the angular operator in Eq.\,\eqref{eq:app-na-radial-operators}
in terms of the background profiles, in a basis of definite
helicity and charge under the phase rotation that leaves the vacuum
doublet invariant. 
We order the fluctuation vectors as%
\footnote{We take
$a_\pm=(a_\rho\pm i\,a_{\hat\theta})/\sqrt{2}$ and use the adjoint charge
components $X^+=-(X^{(1)}+iX^{(2)})/\sqrt{2}$, $X^0=X^{(3)}$, and
$X^-=(X^{(1)}-iX^{(2)})/\sqrt{2}$, where $X^{(j)}$ are Cartesian
internal components.}
\begin{align}
\widetilde u_m=
\begin{pmatrix}
\mathbf a_{+,m}\\
\mathbf a_{-,m}\\
\boldsymbol\xi_m\\
\boldsymbol\psi_m\\
\bar{\boldsymbol\psi}_m
\end{pmatrix}\, ,
\qquad
\begin{aligned}
\mathbf a_{\hat{h},m}&=(a_{\hat{h}}^+,a_{\hat{h}}^0,a_{\hat{h}}^-)_m^T,\\
\boldsymbol\xi_m&=(\xi^+,\xi^0,\xi^-)_m^T,\\
\boldsymbol\psi_m&=(\psi^0,\psi^+)_m^T,\\
\bar{\boldsymbol\psi}_m&=(\bar\psi^0,\bar\psi^-)_m^T\, .
\end{aligned}
\end{align}
The subscripts on $\hat{h}$ denote helicity. The superscripts denote the combined U(1) charge.  
The reality conditions are
\begin{align}    (a_{h,m}^{q})^*=\epsilon_q\,a_{-h,-m}^{-q},
\qquad (\xi_m^q)^*=\epsilon_q\,\xi_{-m}^{-q},
\qquad \bar{\boldsymbol\psi}_m=(\boldsymbol\psi_{-m})^*\ ,    \label{eq:nonano-helicity-charge-reality}
\end{align}
where $\epsilon_0=1$ and $\epsilon_{\pm1}=-1$.

In this basis, the full angular operator  is given by,
\begin{align}
&L_{E,m} = i (m\mathbf{1}_{13} + T_\mathrm{eff}) \, ,\\[6pt]
&T_{\mathrm{eff}}
    =\operatorname{diag}(T_3+\mathbf{1}_3,T_3-\mathbf{1}_3,T_3,T_2,-T_2)\, ,
  \\[6pt]
    &T_3=
    \begin{pmatrix}
      2Z-1 & \sqrt{2}B & 0\\
      \sqrt{2}B & 0 & \sqrt{2}B\\
      0 & \sqrt{2}B & 1-2Z
    \end{pmatrix}\, ,
    \qquad
    T_2=
    \begin{pmatrix}
      1-Z & -B\\
      -B & Z
    \end{pmatrix}\, .
    \label{eq:nonano-helicity-charge-profiles}
\end{align}
At each radius, the matrices $T_3$ and $T_2$ can be diagonalized as
\begin{gather}
U_3\,
T_3\,U_3^\dagger
=\mathrm{diag}(w,0,-w)\, , \qquad
    {U}_2\,
T_2\,U_2^\dagger=
      \mathrm{diag}(1+w,1-w)/2\, ,\\
    w=\sqrt{(2Z-1)^2+4B^2} \ge 0 \, .
    \label{eq:nonano-helicity-charge-angular-weights}
\end{gather}
The unitary matrices 
$U_{2,3}(r)$ are independent of  $m$.
As a result, we find the matrix inequalities,
\begin{align}
-(1+w)\mathbf{1}_{13}   \preceq T_\mathrm{eff} \preceq (1+w)\mathbf{1}_{13}\, .
\label{eq: range of Teff}
\end{align}

From Eqs.\,\eqref{na:eq:expanded-B} and \eqref{na:eq:expanded-Z},
the $B$ and $Z$ equations give
\begin{align}
    C'-\frac{C}{r}&=\qty((f^2+s^2)+\eta\Phi^2)B-fs-2UD\, ,\\
    D'-\frac{D}{r}&=2UC+Zs^2-(1-Z)f^2\, ,
\end{align}
where $C$ and $D$ are defined in Eq.\,\eqref{eq:nonano:CD}.
These equations lead to 
the differential equation for $w$,
\begin{align}
&\frac12\left[(w^2)''-\frac{(w^2)'}{r}\right]
=4(C^2+D^2)+4\eta\Phi^2B^2
      +(f^2+s^2)w^2-4Bfs-(2Z-1)(f^2-s^2)\, .  
      \label{eq: equation for w}
\end{align}
By Cauchy--Schwarz, we find the inequality, 
\begin{align}
4Bfs+(2Z-1)(f^2-s^2)
&=(2B,\,2Z-1)\cdot(2fs,\,f^2-s^2)\\
&\le \sqrt{4B^2+(2Z-1)^2}\,
       \sqrt{(2fs)^2+(f^2-s^2)^2}\\
&=w(f^2+s^2)\, .
\end{align}

Thus, by substituting the inequality into Eq.\,\eqref{eq: equation for w}, we find 
$o(r)=w(r)^2-1$ satisfies
\begin{align}
    o''-\frac{o'}{r}-\frac{2(f^2+s^2)w}{1+w}\,o
    \ge 8(C^2+D^2)+8\eta\Phi^2B^2 \ge 0\, .
    \label{eq:nonano-angular-connection-bound}
\end{align}
The boundary values $B(0)=B(\infty)=0$, $Z(0)=0$, and $Z(\infty)=1$
give $o(0)=o(\infty)=0$.
Thus, with the boundary condition of $o$ 
and the positivity of the right-handed side 
excludes $o(r)>0$ for
$0<r<\infty$,
and hence, we find
$0\le w\le 1$ for
$0<r<\infty$.

For $m\ge2$, the lower bound in Eq.\,\eqref{eq: range of Teff} and $w\le 1$
give the pointwise matrix inequality
\begin{align}
    -L_m^2+L_2^2
    &=(m-2)\bigl[(m+2)\mathbf{1}_{13}+2T_{\rm eff}\bigr]
    \succeq (m-2)(m-2w)\mathbf{1}_{13}
     \succeq (m-2)^2 \mathbf{1}_{13}\, .
    \label{eq:nonano-high-m-angular-comparison}
\end{align}
On smooth radial profiles $u$ compactly supported in $(0,\infty)$,
Eq.~\eqref{eq:nonano-high-m-hessian} gives
\begin{align}
   \langle u, \widehat{\mathcal H}_m
   u\rangle_r
   - \langle u, \widehat{\mathcal H}_2
   u\rangle_r
      =\left\langle u,\frac{-L_m^2+L_2^2}{r^2}u\right\rangle_r\ge (m-2)^2\int_0^\infty |u(r)|^2\,\frac{dr}{r}\, .
    \label{eq:nonano-high-m-form-comparison}
\end{align}
For the smooth mode functions $u_m$ satisfying
Eqs.\,\eqref{eq:na-stab-scalar-origin}
and \eqref{eq:na-stab-vector-origin}, 
$\langle u_m, \widehat{\mathcal{H}}_2
u_m\rangle_r$ is well defined. 
Thus, 
the absence of the negative mode for
$\widehat{\mathcal{H}}_2$ guarantees the absence of the negative mode for 
$\widehat{\mathcal{H}}_m$ for $m>2$ due to the inequality in Eq.\,\eqref{eq:nonano-high-m-form-comparison}. 
Reality of the mode expansion also gives the same conclusion for $m<-2$.

\subsection{Numerical implementation of the stability analysis}
\label{app:na-numerical-procedure}

We use a Legendre--Galerkin discretization on $0\leq r\leq R$,
where $R$ is the dimensionless outer radius.
For each angular sector $m$, we express both the fluctuations and
$\widehat{\mathcal H}_m$ in an orthonormal basis of scalar components
of definite weight and gauge-field helicity components.
The latter are the normalized combinations
$(a_{\rho,m}\pm i a_{\hat\theta,m})/\sqrt{2}$,
with the internal gauge index suppressed.
Denoting the radial components in this basis by $u_{E,m}(r)$,
we expand each component separately as
\begin{align}
    u_{E,m}^{(N_r)}(r)
    &=
    \sum_{k=0}^{N-1}
    c_{Ek}^{(m)}\,v_k^{(\ell_E)}(r)
    \, .
    \label{eq:na-num-basis-expansion}
\end{align}
Here $E=1,\ldots,13$ labels the components, and $N_r$ is the number
of radial basis functions per component.

To implement the regularity conditions discussed in
Subsec.\,\ref{subsec:nonano-angular-sectors},
we introduce the radial functions
\begin{align}
    v_k^{(\ell)}(r)
    &=
    \hat r^\ell(1-\hat r^2)P_k(2\hat r^2-1)
    \, ,
    \qquad
    \hat r=\frac{r}{R}
    \, ,
    \label{eq:na-num-legendre-basis}
\end{align}
where $P_k$ is a Legendre polynomial.
For a scalar component of definite weight, $\ell_E=|n|$,
whereas the two gauge-field helicity components require
$\ell_E=|n\pm1|$, with $n=m+w_X$.
The radial functions depend on the component label $E$ only
through $\ell_E$.
The factor $\hat r^{\ell_E}$ imposes the required behavior at the
origin, while $1-\hat r^2$ ensures that the fluctuations vanish
at $r=R$.
For fixed $\ell$, the radial functions $v_k^{(\ell)}$ are linearly
independent but are not mutually orthogonal under the radial
inner product
\begin{align}
    \langle f,g\rangle_r
    &=
    \int_0^R r\,dr\,f^*(r)g(r)
    \, .
    \label{eq:na-num-inner-product}
\end{align}

Substituting the component expansions
in Eq.\,\eqref{eq:na-num-basis-expansion} into
Eq.\,\eqref{eq:na-num-eigenvalue} and projecting the equation
for component $E$ onto each $v_k^{(\ell_E)}$ gives the
Galerkin matrix problem.
Writing $(\widehat{\mathcal H}_m)_{EF}$ for the operator
components in the basis specified above, we define
\begin{align}
    (K_m)_{Ek,Fl}
    &=
    \left\langle
        v_k^{(\ell_E)},
        (\widehat{\mathcal H}_m)_{EF}v_l^{(\ell_F)}
    \right\rangle_r
    \, ,
    \notag\\
    (N_m)_{Ek,Fl}
    &=
    \delta_{EF}
    \left\langle
        v_k^{(\ell_E)},v_l^{(\ell_E)}
    \right\rangle_r
    \, .
    \label{eq:na-num-galerkin}
\end{align}
Collecting the coefficients $c_{Ek}^{(m)}$ into the
$13N_r$-component vector $\boldsymbol c_m$,
we obtain the generalized eigenvalue problem
\begin{align}
    K_m\,\boldsymbol c_m
    &=
    \hat\Lambda\,N_m\,\boldsymbol c_m
    \, .
    \label{eq:na-num-matrix-eigenvalue}
\end{align}
Both matrices have dimension $13N_r\times13N_r$.
The overlap matrix $N_m$ is block diagonal in the component
indices but is generally nondiagonal in the radial basis indices.
It is Hermitian positive definite.%
\footnote{
The generalized eigenvalue problem can equivalently be reduced
to a standard Hermitian problem using the Cholesky factorization
$N_m=C_mC_m^\dagger$.
Defining
$\widetilde K_m=C_m^{-1}K_m(C_m^\dagger)^{-1}$
and $\boldsymbol y_m=C_m^\dagger\boldsymbol c_m$,
one obtains
$\widetilde K_m\boldsymbol y_m=\hat\Lambda\boldsymbol y_m$,
with $\widetilde K_m$ Hermitian.
}
The Hermitian matrix $K_m$ retains all background-dependent
coefficients and couplings among the thirteen fluctuation
components.
Thus, the componentwise expansion yields a coupled eigenvalue
problem.

Convergence was checked at representative backgrounds using
$N=80$, $120$, and $160$ at $R=25$ in the sectors
$m=0,\ldots,2$.
\subsection{Symmetry zero modes and numerical stability checks}
\label{subsec:nonano-zero-modes}

To distinguish genuine instabilities from small negative eigenvalues
caused by numerical shifts of symmetry zero modes, we construct
reference modes directly from the continuous symmetries of the
background.
A core-condensed solution with a nonzero condensate has three real
symmetry zero modes, i.e., two transverse translations and one phase mode in Eq.\,\eqref{eq: phase shift}.

The normalizable
background-gauge representatives of the transverse translations are
\begin{align}
 u_{(j)}
 =
 \left(
     \bar F_{ji}\, ,
     \bar D_j\bar\phi\, ,
     \bar D_j\bar h
 \right)
 \, ,
 \qquad j=x,y
 \, .
 \label{eq:na-stab-translation-modes}
\end{align}
They satisfy $\mathcal G^\dagger u_{(j)}=0$ by the background
field equations, and hence $\mathcal{H}_{\mathrm{gf}}u_{(j)}=0$.
Their circular combinations belong to
$m=\pm1$.

The phase family in Eq.\,\eqref{eq: phase shift} gives the localized $m=0$ tangent
\begin{alignat}{2}
 &\psi_\chi
 =
 \begin{pmatrix}
     0\\ ivs(r)
 \end{pmatrix}
 \, ,
 &&\qquad
 \xi_\chi^a=0
 \, ,
 \notag\\
 &a_{i,\chi}^{\pm}
 =\mp i\bar A_i^{\pm}
 \, ,
 &&\qquad
 a_{i,\chi}^{3}=0
 \, .
 \label{eq:na-stab-phase-mode}
\end{alignat}
This tangent satisfies $\mathcal 
H u_\chi=0$ while $\mathcal{H}_{\mathrm{gf}}u_\chi \neq 0$.
Instead, $\mathcal{H}_{\mathrm{gf}}$ 
has the phase shift zero mode,
\begin{align}
 u_\chi^{\mathrm{bg}}
 =
 \left(
     1-\mathcal G\mathcal M^{-1}\mathcal G^\dagger
 \right)u_\chi
 \, ,
 \qquad
 \mathcal M=\mathcal G^\dagger\mathcal G
 \, .
 \label{eq:na-stab-phase-projection}
\end{align}

A possible diagnostic for spurious negative eigenvalues is the
overlap of a computed fluctuation with independently constructed
symmetry zero modes.
Let $z_a(r)$ ($a=1,2,3$) denote the
symmetry zero modes in a given angular sector, orthonormalized
with respect to the radial inner product,
$\langle z_a,z_b\rangle_r=\delta_{ab}$.
For a computed mode $u_m(r)$ normalized by
$\langle u_m,u_m\rangle_r=1$, define
\begin{align}
 w_{\mathrm{sym}}
 =
 \sum_a
 \left|
     \langle z_a,u_m\rangle_r
 \right|^2
 \, .
 \label{eq:na-stab-symmetry-overlap}
\end{align}
A value near unity indicates that the computed mode lies
predominantly in the symmetry-mode subspace.
This overlap should be considered together with convergence.
A numerical shift of a symmetry zero mode should approach zero
as the basis size and outer radius are increased and the
background solution is refined.
A genuine instability requires a negative eigenvalue whose sign
remains resolved under these checks and a mode distinguishable
from the symmetry subspace.

\bibliographystyle{apsrev4-1}
\bibliography{ref}

@article{Witten:1984eb,
    author = "Witten, Edward",
    title = "{Superconducting Strings}",
    reportNumber = "PRINT-84-0763 (IAS,-PRINCETON)",
    doi = "10.1016/0550-3213(85)90022-7",
    journal = "Nucl. Phys. B",
    volume = "249",
    pages = "557--592",
    year = "1985"
}

@article{Servant:2023tua,
    author = "Servant, G{\'e}raldine and Simakachorn, Peera",
    title = "{Ultrahigh frequency primordial gravitational waves beyond the kHz: The case of cosmic strings}",
    eprint = "2312.09281",
    archivePrefix = "arXiv",
    primaryClass = "hep-ph",
    reportNumber = "DESY-23-202, CERN-TH-2023-226",
    doi = "10.1103/PhysRevD.109.103538",
    journal = "Phys. Rev. D",
    volume = "109",
    number = "10",
    pages = "103538",
    year = "2024"
}

@article{Maji:2023fhv,
    author = "Maji, Rinku and Park, Wan-Il",
    title = "{Supersymmetric $U(1)_{B-L}$ flat direction and NANOGrav 15 year data}",
    eprint = "2308.11439",
    archivePrefix = "arXiv",
    primaryClass = "hep-ph",
    doi = "10.1088/1475-7516/2024/01/015",
    journal = "JCAP",
    volume = "01",
    pages = "015",
    year = "2024"
}

@article{Afzal:2023kqs,
    author = "Afzal, Adeela and Shafi, Qaisar and Tiwari, Amit",
    title = "{Gravitational wave emission from metastable current-carrying strings in E6}",
    eprint = "2311.05564",
    archivePrefix = "arXiv",
    primaryClass = "hep-ph",
    doi = "10.1016/j.physletb.2024.138516",
    journal = "Phys. Lett. B",
    volume = "850",
    pages = "138516",
    year = "2024"
}

@article{Lazarides:2023rqf,
    author = "Lazarides, George and Maji, Rinku and Moursy, Ahmad and Shafi, Qaisar",
    title = "{Inflation, superheavy metastable strings and gravitational waves in non-supersymmetric flipped SU(5)}",
    eprint = "2308.07094",
    archivePrefix = "arXiv",
    primaryClass = "hep-ph",
    doi = "10.1088/1475-7516/2024/03/006",
    journal = "JCAP",
    volume = "03",
    pages = "006",
    year = "2024"
}

@article{Lazarides:2023ksx,
    author = "Lazarides, George and Maji, Rinku and Shafi, Qaisar",
    title = "{Superheavy quasistable strings and walls bounded by strings in the light of NANOGrav 15~year data}",
    eprint = "2306.17788",
    archivePrefix = "arXiv",
    primaryClass = "hep-ph",
    doi = "10.1103/PhysRevD.108.095041",
    journal = "Phys. Rev. D",
    volume = "108",
    number = "9",
    pages = "095041",
    year = "2023"
}

@article{Antusch:2024nqg,
    author = "Antusch, Stefan and Hinze, Kevin and Saad, Shaikh",
    title = "{Explaining PTA results by metastable cosmic strings from SO(10) GUT}",
    eprint = "2406.17014",
    archivePrefix = "arXiv",
    primaryClass = "hep-ph",
    doi = "10.1088/1475-7516/2024/10/007",
    journal = "JCAP",
    volume = "10",
    pages = "007",
    year = "2024"
}

@article{Fu:2023mdu,
    author = "Fu, Bowen and King, Stephen F. and Marsili, Luca and Pascoli, Silvia and Turner, Jessica and Zhou, Ye-Ling",
    title = "{Testing realistic SO(10) SUSY GUTs with proton decay and gravitational waves}",
    eprint = "2308.05799",
    archivePrefix = "arXiv",
    primaryClass = "hep-ph",
    reportNumber = "IPPP/23/41",
    doi = "10.1103/PhysRevD.109.055025",
    journal = "Phys. Rev. D",
    volume = "109",
    number = "5",
    pages = "055025",
    year = "2024"
}

@article{Maji:2025thf,
    author = "Maji, Rinku and Shafi, Qaisar",
    title = "{Superheavy metastable strings in SO(10)}",
    eprint = "2504.09055",
    archivePrefix = "arXiv",
    primaryClass = "hep-ph",
    doi = "10.1007/JHEP06(2025)217",
    journal = "JHEP",
    volume = "06",
    pages = "217",
    year = "2025"
}

@article{Antusch:2024qpb,
    author = "Antusch, Stefan and Trailovi{\'c}, Katarina",
    title = "{Cosmic strings from Tribrid inflation}",
    eprint = "2406.12521",
    archivePrefix = "arXiv",
    primaryClass = "hep-ph",
    doi = "10.1088/1475-7516/2024/10/095",
    journal = "JCAP",
    volume = "10",
    pages = "095",
    year = "2024"
}

@article{Pallis:2024joc,
    author = "Pallis, C.",
    title = "{T-model Higgs inflation and metastable cosmic strings}",
    eprint = "2409.14338",
    archivePrefix = "arXiv",
    primaryClass = "hep-ph",
    doi = "10.1007/JHEP01(2025)178",
    journal = "JHEP",
    volume = "01",
    pages = "178",
    year = "2025"
}

@article{Chitose:2024pmz,
    author = "Chitose, Akifumi and Ibe, Masahiro and Neda, Shunsuke and Shirai, Satoshi",
    title = "{Gravitational waves from metastable cosmic strings in supersymmetric new inflation model}",
    eprint = "2411.13299",
    archivePrefix = "arXiv",
    primaryClass = "hep-ph",
    reportNumber = "IPMU24-0043",
    doi = "10.1088/1475-7516/2025/04/010",
    journal = "JCAP",
    volume = "04",
    pages = "010",
    year = "2025"
}

@article{Domcke:2026xza,
    author = "Domcke, Valerie and Hamada, Yu",
    title = "{The decay rate of metastable cosmic strings beyond the thin-string approximation}",
    eprint = "2606.03008",
    archivePrefix = "arXiv",
    primaryClass = "hep-ph",
    reportNumber = "CERN-TH-2026-106, OU-HET-1315",
    doi = "10.1007/JHEP09(2026)219",
    journal = "JHEP",
    volume = "09",
    pages = "219",
    year = "2026"
}

@article{Tranchedone:2026lav,
    author = "Tranchedone, Lorenzo and Carragher, Ethan and Hardy, Edward and Koscelansk{\'a} van IJcken, Nat{\'a}lie",
    title = "{Metastable cosmic strings are broken at the start}",
    eprint = "2601.04320",
    archivePrefix = "arXiv",
    primaryClass = "hep-ph",
    doi = "10.1007/JHEP07(2026)214",
    journal = "JHEP",
    volume = "07",
    pages = "214",
    year = "2026"
}

@article{Hu:2025sxv,
    author = "Hu, Yifan and Kamada, Kohei",
    title = "{Gravitational waves from metastable cosmic strings in the delayed scaling scenario}",
    eprint = "2501.18380",
    archivePrefix = "arXiv",
    primaryClass = "astro-ph.CO",
    doi = "10.1088/1475-7516/2025/04/044",
    journal = "JCAP",
    volume = "04",
    pages = "044",
    year = "2025"
}

@article{Lazarides:1981fv,
    author = "Lazarides, George and Shafi, Q. and Walsh, T. F.",
    title = "{Cosmic Strings and Domains in Unified Theories}",
    reportNumber = "CERN-TH-3118",
    doi = "10.1016/0550-3213(82)90052-9",
    journal = "Nucl. Phys. B",
    volume = "195",
    pages = "157--172",
    year = "1982"
}

@article{Vilenkin:1982hm,
    author = "Vilenkin, A.",
    title = "{COSMOLOGICAL EVOLUTION OF MONOPOLES CONNECTED BY STRINGS}",
    doi = "10.1016/0550-3213(82)90037-2",
    journal = "Nucl. Phys. B",
    volume = "196",
    pages = "240--258",
    year = "1982"
}

@article{Chitose:2025cmt,
    author = "Chitose, Akifumi and Ibe, Masahiro and Shirai, Satoshi and Wen, Yaxuan",
    title = "{Cosmic strings in multi-step symmetry breaking}",
    eprint = "2506.15194",
    archivePrefix = "arXiv",
    primaryClass = "hep-ph",
    reportNumber = "IPMU25-0023",
    doi = "10.1007/JHEP02(2026)166",
    journal = "JHEP",
    volume = "02",
    pages = "166",
    year = "2026"
}

@article{Chitose:2023dam,
    author = "Chitose, Akifumi and Ibe, Masahiro and Nakayama, Yuhei and Shirai, Satoshi and Watanabe, Keiichi",
    title = "{Revisiting metastable cosmic string breaking}",
    eprint = "2312.15662",
    archivePrefix = "arXiv",
    primaryClass = "hep-ph",
    reportNumber = "IPMU23-0054",
    doi = "10.1007/JHEP04(2024)068",
    journal = "JHEP",
    volume = "04",
    pages = "068",
    year = "2024"
}

@article{Blasi:2026iyq,
    author = "Blasi, Simone and Grandjean, Maxime and Mariotti, Alberto",
    title = "{Metastable strings at PTAs: classical stability analysis}",
    eprint = "2605.03003",
    archivePrefix = "arXiv",
    primaryClass = "hep-ph",
    reportNumber = "DESY-26-062",
    doi = "10.1007/JHEP10(2026)049",
    journal = "JHEP",
    volume = "10",
    pages = "049",
    year = "2026"
}

@article{Vachaspati:1992fi,
    author = "Vachaspati, Tanmay",
    title = "{Vortex solutions in the Weinberg-Salam model}",
    reportNumber = "TUTP-91-12",
    doi = "10.1103/PhysRevLett.68.1977",
    journal = "Phys. Rev. Lett.",
    volume = "68",
    pages = "1977--1980",
    year = "1992",
    note = "[Erratum: Phys.Rev.Lett. 69, 216 (1992)]"
}

@article{Vachaspati:1991dz,
    author = "Vachaspati, T. and Achucarro, A.",
    title = "{Semilocal cosmic strings}",
    doi = "10.1103/PhysRevD.44.3067",
    journal = "Phys. Rev. D",
    volume = "44",
    pages = "3067--3071",
    year = "1991"
}

@article{NANOGrav:2023gor,
    author = "Agazie, Gabriella and others",
    collaboration = "NANOGrav",
    title = "{The NANOGrav 15 yr Data Set: Evidence for a Gravitational-wave Background}",
    eprint = "2306.16213",
    archivePrefix = "arXiv",
    primaryClass = "astro-ph.HE",
    doi = "10.3847/2041-8213/acdac6",
    journal = "Astrophys. J. Lett.",
    volume = "951",
    number = "1",
    pages = "L8",
    year = "2023"
}

@article{EPTA:2023fyk,
    author = "Antoniadis, J. and others",
    collaboration = "EPTA, InPTA",
    title = "{The second data release from the European Pulsar Timing Array - III. Search for gravitational wave signals}",
    eprint = "2306.16214",
    archivePrefix = "arXiv",
    primaryClass = "astro-ph.HE",
    doi = "10.1051/0004-6361/202346844",
    journal = "Astron. Astrophys.",
    volume = "678",
    pages = "A50",
    year = "2023"
}

@article{Reardon:2023gzh,
    author = "Reardon, Daniel J. and others",
    title = "{Search for an Isotropic Gravitational-wave Background with the Parkes Pulsar Timing Array}",
    eprint = "2306.16215",
    archivePrefix = "arXiv",
    primaryClass = "astro-ph.HE",
    doi = "10.3847/2041-8213/acdd02",
    journal = "Astrophys. J. Lett.",
    volume = "951",
    number = "1",
    pages = "L6",
    year = "2023"
}

@article{Xu:2023wog,
    author = "Xu, Heng and others",
    title = "{Searching for the Nano-Hertz Stochastic Gravitational Wave Background with the Chinese Pulsar Timing Array Data Release I}",
    eprint = "2306.16216",
    archivePrefix = "arXiv",
    primaryClass = "astro-ph.HE",
    doi = "10.1088/1674-4527/acdfa5",
    journal = "Res. Astron. Astrophys.",
    volume = "23",
    number = "7",
    pages = "075024",
    year = "2023"
}

@article{Buchmuller:2021mbb,
    author = "Buchmuller, Wilfried and Domcke, Valerie and Schmitz, Kai",
    title = "{Stochastic gravitational-wave background from metastable cosmic strings}",
    eprint = "2107.04578",
    archivePrefix = "arXiv",
    primaryClass = "hep-ph",
    reportNumber = "CERN-TH-2021-107, DESY 21-101",
    doi = "10.1088/1475-7516/2021/12/006",
    journal = "JCAP",
    volume = "12",
    number = "12",
    pages = "006",
    year = "2021"
}

@article{Buchmuller:2023aus,
    author = "Buchmuller, Wilfried and Domcke, Valerie and Schmitz, Kai",
    title = "{Metastable cosmic strings}",
    eprint = "2307.04691",
    archivePrefix = "arXiv",
    primaryClass = "hep-ph",
    reportNumber = "CERN-TH-2023-118, MS-TP-23-37, DESY-23-117",
    doi = "10.1088/1475-7516/2023/11/020",
    journal = "JCAP",
    volume = "11",
    pages = "020",
    year = "2023"
}

@article{NANOGrav:2023hvm,
    author = "Afzal, Adeela and others",
    collaboration = "NANOGrav",
    title = "{The NANOGrav 15 yr Data Set: Search for Signals from New Physics}",
    eprint = "2306.16219",
    archivePrefix = "arXiv",
    primaryClass = "astro-ph.HE",
    reportNumber = "FERMILAB-PUB-23-589-T",
    doi = "10.3847/2041-8213/acdc91",
    journal = "Astrophys. J. Lett.",
    volume = "951",
    number = "1",
    pages = "L11",
    year = "2023",
    note = "[Erratum: Astrophys. J. Lett. 971, L27 (2024)]"
}

@article{Shifman:2002yi,
    author = "Shifman, M. and Yung, Alexei",
    title = "{Metastable strings in Abelian Higgs models embedded in nonAbelian theories: Calculating the decay rate}",
    eprint = "hep-th/0205025",
    archivePrefix = "arXiv",
    reportNumber = "TPI-MINN-02-11, UMN-TH-2051-02",
    doi = "10.1103/PhysRevD.66.045012",
    journal = "Phys. Rev. D",
    volume = "66",
    pages = "045012",
    year = "2002"
}

@article{tHooft:1974kcl,
    author = "'t Hooft, Gerard",
    editor = "Taylor, J. C.",
    title = "{Magnetic Monopoles in Unified Gauge Theories}",
    reportNumber = "CERN-TH-1876",
    doi = "10.1016/0550-3213(74)90486-6",
    journal = "Nucl. Phys. B",
    volume = "79",
    pages = "276--284",
    year = "1974"
}

@article{Polyakov:1974ek,
    author = "Polyakov, Alexander M.",
    editor = "Taylor, J. C.",
    title = "{Particle Spectrum in Quantum Field Theory}",
    reportNumber = "PRINT-74-1566 (LANDAU-INST)",
    journal = "JETP Lett.",
    volume = "20",
    pages = "194--195",
    year = "1974"
}

@article{Abrikosov:1956sx,
    author = "Abrikosov, A. A.",
    title = "{On the Magnetic Properties of Superconductors of the Second Group}",
    journal = "Sov. Phys. JETP",
    volume = "5",
    pages = "1174--1182",
    year = "1957"
}

@article{Nielsen:1973cs,
    author = "Nielsen, Holger Bech and Olesen, P.",
    editor = "Taylor, J. C.",
    title = "{Vortex Line Models for Dual Strings}",
    doi = "10.1016/0550-3213(73)90350-7",
    journal = "Nucl. Phys. B",
    volume = "61",
    pages = "45--61",
    year = "1973"
}

@article{Preskill:1992ck,
    author = "Preskill, John and Vilenkin, Alexander",
    title = "{Decay of metastable topological defects}",
    eprint = "hep-ph/9209210",
    archivePrefix = "arXiv",
    reportNumber = "HUTP-92-A018, CALT-68-1786",
    doi = "10.1103/PhysRevD.47.2324",
    journal = "Phys. Rev. D",
    volume = "47",
    pages = "2324--2342",
    year = "1993"
}

@article{Chitose:2025qyt,
    author = "Chitose, Akifumi and Ibe, Masahiro and Neda, Shunsuke and Shirai, Satoshi",
    title = "{Do Cosmic String Segments Emit Gravitational Waves?}",
    eprint = "2507.12386",
    archivePrefix = "arXiv",
    primaryClass = "hep-ph",
    reportNumber = "IPMU25-0039",
    month = "7",
    year = "2025"
}

@article{Bogomolny:1975de,
    author = "Bogomolny, E. B.",
    title = "{Stability of Classical Solutions}",
    reportNumber = "PRINT-76-0543 (LANDAU-INST.)",
    journal = "Sov. J. Nucl. Phys.",
    volume = "24",
    pages = "449",
    year = "1976"
}

@article{Wilson:1974sk,
    author = "Wilson, Kenneth G.",
    editor = "Taylor, J. C.",
    title = "{Confinement of Quarks}",
    reportNumber = "CLNS-262",
    doi = "10.1103/PhysRevD.10.2445",
    journal = "Phys. Rev. D",
    volume = "10",
    pages = "2445--2459",
    year = "1974"
}

@article{Goodband:1995rt,
    author = "Goodband, Michael and Hindmarsh, Mark",
    title = "{Bound states and instabilities of vortices}",
    eprint = "hep-ph/9503457",
    archivePrefix = "arXiv",
    reportNumber = "SUSX-TH-95-71",
    doi = "10.1103/PhysRevD.52.4621",
    journal = "Phys. Rev. D",
    volume = "52",
    pages = "4621--4632",
    year = "1995"
}

@article{Goodband:1995he,
    author = "Goodband, Michael and Hindmarsh, Mark",
    title = "{Instabilities of electroweak strings}",
    eprint = "hep-ph/9505357",
    archivePrefix = "arXiv",
    reportNumber = "SUSX-TH-95-72",
    doi = "10.1016/0370-2693(95)01198-Y",
    journal = "Phys. Lett. B",
    volume = "363",
    pages = "58--64",
    year = "1995"
}
\end{document}